\documentclass[letterpaper]{article}
\usepackage[preprint]{aaai2027}
\usepackage[hyphens]{url}
\usepackage{graphicx}
\usepackage{natbib}
\usepackage{caption}
\usepackage{amsmath,amssymb}
\usepackage{booktabs}
\usepackage{multirow}
\newcommand{\StAccClaude}{87.2}
\newcommand{\StAgentCostHi}{2.9}
\newcommand{\StAgentCostLo}{1.3}
\newcommand{\StAgentLatHi}{3.1}
\newcommand{\StAgentLatLo}{2.1}
\newcommand{\StAgentRequests}{10{,}560}
\newcommand{\StAgentVsDirectClaude}{$+0.6$}
\newcommand{\StAgentVsDirectGpt}{$-0.7$}
\newcommand{\StAgentVsDirectKimi}{$+0.7$}
\newcommand{\StAnswerCostClaude}{77}
\newcommand{\StAnswerCostKimi}{33}
\newcommand{\StAnswerLatAgentClaude}{4.2}
\newcommand{\StAnswerLatAgentGpt}{5.2}
\newcommand{\StAnswerLatAgentKimi}{7.8}
\newcommand{\StAnswerLatDirectClaude}{4.1}
\newcommand{\StAnswerLatDirectGpt}{5.2}
\newcommand{\StAnswerLatDirectKimi}{8.0}
\newcommand{\StBaseP}{0.2}
\newcommand{\StBaseRps}{7{,}700}
\newcommand{\StBatchIntervals}{18}
\newcommand{\StCallsTotal}{48{,}400}
\newcommand{\StCentsAgentClaude}{0.62}
\newcommand{\StCentsDirectClaude}{0.48}
\newcommand{\StCiWidthHi}{four}
\newcommand{\StCiWidthLo}{two}
\newcommand{\StClaudeDebateOwn}{one}
\newcommand{\StClaudeRequests}{4{,}799}
\newcommand{\StClaudeRequestsAll}{4{,}800}
\newcommand{\StClientLines}{171}
\newcommand{\StConsMixedAcc}{86.3}
\newcommand{\StConsMixedAny}{91.8}
\newcommand{\StConsMixedNoConsensus}{15}
\newcommand{\StConsMixedReached}{98.4}
\newcommand{\StConsMixedStrongAgree}{876}
\newcommand{\StConsMixedTieHi}{86.7}
\newcommand{\StConsMixedTieLo}{86.6}
\newcommand{\StConsMixedUnanimous}{80.2}
\newcommand{\StConsMixedVsDirect}{$-0.4$}
\newcommand{\StConsSameAcc}{87.6}
\newcommand{\StConsSameAny}{89.3}
\newcommand{\StConsSameAnyGap}{2.3}
\newcommand{\StConsSameNoConsensus}{3}
\newcommand{\StConsSameReached}{99.7}
\newcommand{\StConsSameTieHi}{87.8}
\newcommand{\StConsSameTieLo}{87.6}
\newcommand{\StConsSameTieVsSingle}{$+0.8$}
\newcommand{\StConsSameTieVsSingleHi}{$+1.6$}
\newcommand{\StConsSameTieVsSingleLo}{$+0.1$}
\newcommand{\StConsSameTieVsSingleOtherA}{$+0.6$}
\newcommand{\StConsSameTieVsSingleOtherB}{$+0.7$}
\newcommand{\StConsSameTieVsSingleP}{0.05}
\newcommand{\StConsSameUnanimous}{94.8}
\newcommand{\StConsSameVsDirect}{$+0.9$}
\newcommand{\StConsSameVsSingle}{$+0.6$}
\newcommand{\StConsSameVsSingleHi}{$+1.4$}
\newcommand{\StConsSameVsSingleLo}{$-0.2$}
\newcommand{\StCutOff}{31}
\newcommand{\StCutOffAnswered}{29}
\newcommand{\StDirectAgentDiffHi}{4.9}
\newcommand{\StDirectAgentDiffLo}{3.9}
\newcommand{\StDownReleased}{3.5}
\newcommand{\StDriftFirst}{1.3}
\newcommand{\StDriftLast}{37}
\newcommand{\StDriftProcess}{9.6}
\newcommand{\StDriftServed}{4{,}000}
\newcommand{\StDriftStream}{3.3}
\newcommand{\StDriftStreamLast}{12.8}
\newcommand{\StDriftStreamLookup}{12.7}
\newcommand{\StDriftWindow}{250}
\newcommand{\StFallbackClaudeHi}{572}
\newcommand{\StFallbackClaudeLo}{559}
\newcommand{\StFallbackGpt}{480}
\newcommand{\StFallbackKimiA}{955}
\newcommand{\StFallbackKimiB}{958}
\newcommand{\StFastestRequest}{3.8}
\newcommand{\StFinanceSkillCompleted}{33}
\newcommand{\StFinanceSkillRate}{79}
\newcommand{\StFinanceSkillSelected}{42}
\newcommand{\StGatedCents}{1.13}
\newcommand{\StGatedFullCents}{1.66}
\newcommand{\StGatedRest}{84}
\newcommand{\StGatedSaving}{32}
\newcommand{\StGroupCalls}{35{,}440}
\newcommand{\StGroupDirectRatioHi}{4.5}
\newcommand{\StGroupDirectRatioLo}{3.5}
\newcommand{\StGroupUpperMax}{1.9}
\newcommand{\StInProcessReply}{3.5}
\newcommand{\StInProcessStream}{1.1}
\newcommand{\StInstanceQuestionsPersona}{thirteen}
\newcommand{\StInterruptedLost}{three}
\newcommand{\StKimiPerceptionCost}{34}
\newcommand{\StLatClaude}{10}
\newcommand{\StLifecycleAfter}{37}
\newcommand{\StLlmErrors}{two}
\newcommand{\StNBatches}{three}
\newcommand{\StNPerDomain}{240}
\newcommand{\StNPerDomainBatch}{80}
\newcommand{\StNQ}{960}
\newcommand{\StNQBatch}{320}
\newcommand{\StOutTokAgents}{403}
\newcommand{\StOutTokDirect}{402}
\newcommand{\StOutsideHi}{67}
\newcommand{\StOutsideLo}{23}
\newcommand{\StOverheadRequests}{500}
\newcommand{\StOverheadRuns}{five}
\newcommand{\StPerceptionInterruptedAfter}{445}
\newcommand{\StPerceptionKimiProse}{310}
\newcommand{\StPerceptionKimiUsable}{one}
\newcommand{\StPerceptionProbeCalls}{960}
\newcommand{\StPersonaAcc}{86.3}
\newcommand{\StPersonaAgents}{72}
\newcommand{\StPersonaCostRatio}{2.2}
\newcommand{\StPersonaLossesDirect}{22}
\newcommand{\StPersonaNoAnswer}{16}
\newcommand{\StPersonaRest}{944}
\newcommand{\StPersonaRestAcc}{87.7}
\newcommand{\StPersonaRestAgentAcc}{87.4}
\newcommand{\StPersonaSignP}{0.64}
\newcommand{\StPersonaSkipped}{15}
\newcommand{\StPersonaVsDirect}{$-0.4$}
\newcommand{\StPersonaWinsDirect}{18}
\newcommand{\StPipeCrossAcc}{87.7}
\newcommand{\StPipeCrossCents}{2.16}
\newcommand{\StPipeCrossCut}{42}
\newcommand{\StPipeCrossDebate}{634}
\newcommand{\StPipeCrossDirectRatio}{4.5}
\newcommand{\StPipeCrossEndsWrongShown}{67}
\newcommand{\StPipeCrossEndsWrongWithheld}{69}
\newcommand{\StPipeCrossFixed}{102}
\newcommand{\StPipeCrossFixedAlone}{92}
\newcommand{\StPipeCrossGainAbs}{7.7}
\newcommand{\StPipeCrossGainHi}{$+9.9$}
\newcommand{\StPipeCrossGainLo}{$+5.4$}
\newcommand{\StPipeCrossHarmed}{28}
\newcommand{\StPipeCrossLossesDirect}{21}
\newcommand{\StPipeCrossShownVsWithheld}{$+0.4$}
\newcommand{\StPipeCrossShownVsWithheldHi}{$+1.7$}
\newcommand{\StPipeCrossShownVsWithheldLo}{$-0.8$}
\newcommand{\StPipeCrossSolver}{80.0}
\newcommand{\StPipeCrossVsDirect}{$+1.0$}
\newcommand{\StPipeCrossVsSingle}{$+0.6$}
\newcommand{\StPipeCrossWinsDirect}{31}
\newcommand{\StPipeSameAcc}{87.3}
\newcommand{\StPipeSameBatchA}{$-1.8$}
\newcommand{\StPipeSameBatchB}{$+2.1$}
\newcommand{\StPipeSameBatchBLo}{$+0.1$}
\newcommand{\StPipeSameBatchBLoMany}{$0.0$}
\newcommand{\StPipeSameBatchC}{$+0.3$}
\newcommand{\StPipeSameDebate}{658}
\newcommand{\StPipeSameFixed}{17}
\newcommand{\StPipeSameHarmed}{18}
\newcommand{\StPipeSameLossesDirect}{18}
\newcommand{\StPipeSameShownVsWithheld}{$0.0$}
\newcommand{\StPipeSameShownVsWithheldHi}{$+1.4$}
\newcommand{\StPipeSameShownVsWithheldLo}{$-1.4$}
\newcommand{\StPipeSameSignP}{0.44}
\newcommand{\StPipeSameSolver}{87.4}
\newcommand{\StPipeSameVsDirect}{$+0.6$}
\newcommand{\StPipeSameVsSingle}{$+0.2$}
\newcommand{\StPipeSameWinsDirect}{24}
\newcommand{\StProbeN}{20}
\newcommand{\StRaceConc}{eight}
\newcommand{\StRaceN}{480}
\newcommand{\StRepairSkillLines}{16}
\newcommand{\StRepairTimeoutLines}{16}
\newcommand{\StRepeatDisagree}{4.2}
\newcommand{\StRepeatPairHi}{5.5}
\newcommand{\StRepeatPairLo}{3.2}
\newcommand{\StReviewReasonCents}{0.68}
\newcommand{\StReviewerCentsCot}{0.39}
\newcommand{\StReviewerCentsDebate}{1.47}
\newcommand{\StReviewerCentsHi}{1.57}
\newcommand{\StReviewerCentsLo}{1.42}
\newcommand{\StReviewerCentsReflexion}{1.63}
\newcommand{\StReviewerCotSame}{80}
\newcommand{\StShortcutCut}{28}
\newcommand{\StSingleCallHi}{87.7}
\newcommand{\StSingleCallLo}{86.7}
\newcommand{\StSingleCallMean}{87.1}
\newcommand{\StSkillRepSaveHi}{32}
\newcommand{\StSkillRepSaveLo}{20}
\newcommand{\StSkillRepTimeHi}{36}
\newcommand{\StSkillRepTimeLo}{31}
\newcommand{\StSkillRepeatedGpt}{2}
\newcommand{\StSkillRepeatedKimi}{26}
\newcommand{\StSolverCot}{814}
\newcommand{\StSolverReasonCents}{0.10}
\newcommand{\StSplitAcc}{92.6}
\newcommand{\StSplitCents}{1.64}
\newcommand{\StSplitDirectCents}{0.29}
\newcommand{\StSplitDirectRatio}{5.7}
\newcommand{\StSplitFollows}{93}
\newcommand{\StSplitN}{95}
\newcommand{\StSplitRightDespite}{one}
\newcommand{\StSplitSingleAcc}{93.7}
\newcommand{\StSplitStep}{1.1}
\newcommand{\StSplitVerdictWrong}{four}
\newcommand{\StSplitVsSingle}{$-1.1$}
\newcommand{\StSplitVsSingleHi}{$+2.1$}
\newcommand{\StSplitVsSingleLo}{$-5.3$}
\newcommand{\StStallLongReleased}{163.6}
\newcommand{\StStallLongRepaired}{30.0}
\newcommand{\StStallReleased}{27.5}
\newcommand{\StStallShortLimit}{2.0}
\newcommand{\StStarterCaptured}{64}
\newcommand{\StStarterEarly}{22}
\newcommand{\StStarterEarlyLast}{twelve}
\newcommand{\StStarterFinance}{46}
\newcommand{\StStarterFinanceNumber}{42}
\newcommand{\StStarterHealth}{6}
\newcommand{\StStarterN}{240}
\newcommand{\StStarterRepCaptured}{101}
\newcommand{\StStarterRepCut}{three}
\newcommand{\StStarterRepFinanceKeyword}{39}
\newcommand{\StStarterRepFinanceNumber}{29}
\newcommand{\StStarterRepHealth}{24}
\newcommand{\StStarterRepSre}{9}
\newcommand{\StStarterSre}{12}
\newcommand{\StStemRestP}{3.9}
\newcommand{\StStemRps}{271}
\newcommand{\StStemSseP}{1.6}
\newcommand{\StTestsCollected}{535}
\newcommand{\StTestsFailed}{nine}
\newcommand{\StTestsNew}{six}
\newcommand{\StTestsPassed}{526}
\newcommand{\StTestsPatchedCollected}{541}
\newcommand{\StTestsPatchedPassed}{532}
\newcommand{\StTestsWithArtifacts}{575}
\newcommand{\StTinyCalls}{five}
\newcommand{\StTinyDirect}{one}
\newcommand{\StTokenException}{one call}
\newcommand{\StUsdOther}{5}
\newcommand{\StUsdTotal}{120}
\newcommand{\StWithheldAcc}{87.3}
\newcommand{\StWithheldCents}{1.07}
\newcommand{\StWithheldDebate}{492}
\newcommand{\StWrongBoth}{95}
\newcommand{\StWrongClaude}{126}
\newcommand{\StWrongExpected}{17}
\newcommand{\StWrongGpt}{131}

\title{A Cost Audit of Model Calls, Consensus and Review\\in an Open-Source Agent System}
\author{
Aaron Shen\textsuperscript{\rm 1},
Alfred Shen\textsuperscript{\rm 2}
}
\affiliations{
\textsuperscript{\rm 1}Computer Science Department, UCLA\\
\textsuperscript{\rm 2}Amazon Web Services\\
aaronshen321@g.ucla.edu, alfreshe@amazon.com
}

\begin{document}
\maketitle

\begin{abstract}
We ask what the additional model calls of one open-source agent system contribute to an answer, and whether the collaboration of several agents is worth its cost. We describe the system from its source code and measure it on \StNQ{} MMLU-Pro questions (multiple choice, without tools) with Claude, GPT and Kimi models, running each group once. An agent costs \StAgentCostLo{} to \StAgentCostHi{} times as much as the direct call to the same model and is not detectably more accurate than that call. The source leads us to expect this: of the three to four model calls of a request, only one produces the reply, and it receives no text from the others. A consensus of three agents or a review of one agent by another costs \StGroupDirectRatioLo{} to \StGroupDirectRatioHi{} times as much as the direct call to the Claude model. The 95\% intervals of their differences from a single Claude call (\StSingleCallMean\% correct on average over six runs) include zero and exclude a gain of more than \StGroupUpperMax{} points. A Claude reviewer raises the accuracy of a Kimi agent from \StPipeCrossSolver\% to \StPipeCrossAcc\% but reaches \StWithheldAcc\% without the Kimi reply. On \StSplitN{} two-statement questions divided between two agents, the pair answers \StSplitAcc\% correctly, against \StSplitSingleAcc\% for a single call with both statements. With two of the three model configurations, the system cannot use the output of its chain-of-thought call, and no error is reported. After a member fails, the consensus pattern reports success even if the two remaining members disagree. We recommend that reports on agent systems state what reaches the prompt that produces the reply, give cost per phase, compare a review with the reviewer alone, and test the failure of a member.
\end{abstract}

\section{Introduction}

A question can be sent to a language model in three ways: in one direct call, through an agent that makes several calls before it answers, or through a group of agents that vote or review one another. The second and third ways add model calls, and with them cost. On the \StNQ{} MMLU-Pro questions of this study, a direct call to a Claude model costs \StCentsDirectClaude{} cents per question. An agent on the same model makes three to four calls, one of which produces the reply, and costs \StCentsAgentClaude{} cents. Six runs of that one call, one direct and five inside agents, answer \StSingleCallMean\% of the questions correctly on average. A review, in which a Claude agent checks the replies of an agent on a weaker model, Kimi, costs \StPipeCrossCents{} cents and reaches \StPipeCrossAcc\%, which is not detectably more than a single Claude call. The same reviewer reaches \StWithheldAcc\% when it does not see the Kimi reply. We examine what the additional calls do and what they add to the reply.

Agent systems are assembled from protocols, which connect an agent to tools, to peer agents and to user interfaces~\citep{mcp2025spec,a2a2025spec,agui2025,a2ui2025,ehtesham2025survey,yang2025protocols}. Frameworks add patterns in which several agents work on one task, for example by a division into roles, by debate or by review~\citep{wu2023autogen,hong2023metagpt,li2023camel,langgraph2024,crewai2023,guo2024survey}. Controlled studies have found that additional agents and additional model calls do not reliably help~\citep{chen2024more,kim2025scaling,wang2024rethinking,smit2024should}. These studies compare methods and do not examine what one implementation does with its calls.

We do so for one open-source agent system, which has handlers for several protocols behind one gateway. It sends every request through a fixed sequence of perception, reasoning, planning and execution, and for groups of agents that communicate over the Agent2Agent protocol (A2A) it provides three patterns: delegation, consensus and pipeline. We describe what the system's code does at a fixed public revision. In this description we distinguish two ways in which a computation can affect a reply: as \emph{data}, when its text is passed into a later prompt, and as \emph{control}, when it only decides which step runs. We then measure accuracy and cost with models from three vendors, through a vendor-neutral client that the repository lacked and that we added. The findings hold for one system at one revision and for multiple-choice questions without tools; except in one small task, every agent receives the complete question.

\begin{table*}[t]
\centering\small
\begin{tabular}{@{}p{0.215\textwidth}p{0.07\textwidth}p{0.665\textwidth}@{}}
\toprule
Expectation & Evidence & Finding \\
\midrule
Perception, reasoning and planning shape the reply of an agent. & S, P, R & Their outputs supply control but no text to the prompt that produces the reply. With two of the three model configurations, the system cannot use the output of its chain-of-thought call, and no error is reported (Section~\ref{sec:inside}). \\
A consensus or a review is more accurate than a single call. & R & Neither is detectably more accurate than a single Claude call, at 3.5 to 4.5 times the cost of the direct call. A Claude reviewer corrects many answers of a weaker agent, but it is not detectably less accurate when it does not see the reply (Section~\ref{sec:groups}). \\
A group combines information that is divided between its members. & R & With one statement of a two-statement question given to each of two agents, the pipeline pattern answers 92.6\% of the questions correctly, against 93.7\% for a single call with both statements, at 5.7 times its cost (Section~\ref{sec:groups}). \\
A group survives the failure of a member. & P & A consensus continues, and it reports success even if the two remaining members disagree; a pipeline pattern and a delegation fail. A silent member delays a group for about four times the length of its silence (Section~\ref{sec:robust}). \\
\bottomrule
\end{tabular}
\caption{What the architecture of the system leads a reader to expect of a request and of a group, the evidence for each test (S: reading of the source; P: probe without a model; R: paid run with real models), and the finding. Table~\ref{tab:claimsmore} in the appendix adds six expectations about other parts of the system.}
\label{tab:claims}
\end{table*}

In these terms, the calls that an agent makes before the call that produces its reply supply control but no data (Table~\ref{tab:claims}). A review does pass data, since the reviewer reads the first agent's reply, whereas a consensus only counts its members' answers.

\paragraph{Contributions.} (i)~A description of a multi-protocol agent from its source at a fixed revision, which separates the data from the control that each model call supplies (Section~\ref{sec:system}). (ii)~A measurement design that combines source reading, probes without a model and paid runs (Section~\ref{sec:design}). (iii)~Measurements of a request inside one agent, of consensus and review against a single Claude call and against the reviewer alone, of a task whose information is divided between two agents, and of a failing member (Section~\ref{sec:results}). (iv)~A vendor-neutral model client and two small code changes, each with its measured effect. The harness, the raw outputs, the client and the two changes are available at \url{https://github.com/ashen-321/stem-agent-cost-audit}.

\section{Related Work}

Voting over several samples of one model improves accuracy~\citep{wang2023selfconsistency}, and ensembles of agents, debates and layered mixtures have been reported to help on many tasks~\citep{li2024more,du2024improving,wang2024mixture}. Other studies qualify these gains: the benefit of additional calls is not monotone~\citep{chen2024more}, and debate does not reliably beat a single well-prompted agent~\citep{wang2024rethinking,smit2024should}. Capable models may no longer benefit from collaboration~\citep{kim2025scaling}, and on simpler tasks a single agent is often as effective as a group and cheaper~\citep{gao2025single}. Work on communication topologies aims to reduce the tokens that collaboration consumes~\citep{zhang2025cut} or to limit their growth as agents are added~\citep{qian2025scaling}. \citet{kapoor2024agents} argue that agent evaluations should report cost together with accuracy. \citet{cemri2025why} trace many failures of multi-agent systems to the organization of the system. Agent systems are usually evaluated on end-task benchmarks~\citep{liu2023agentbench,mialon2023gaia,yao2024taubench}, which do not show what the layer between the agents costs. Our study follows the cost-aware line, but its unit of analysis is an implementation: we measure the patterns that a system provides, through the protocol over which they run.

\section{The System as Implemented}\label{sec:system}

\begin{figure*}[t]
\centering
\includegraphics[width=\textwidth]{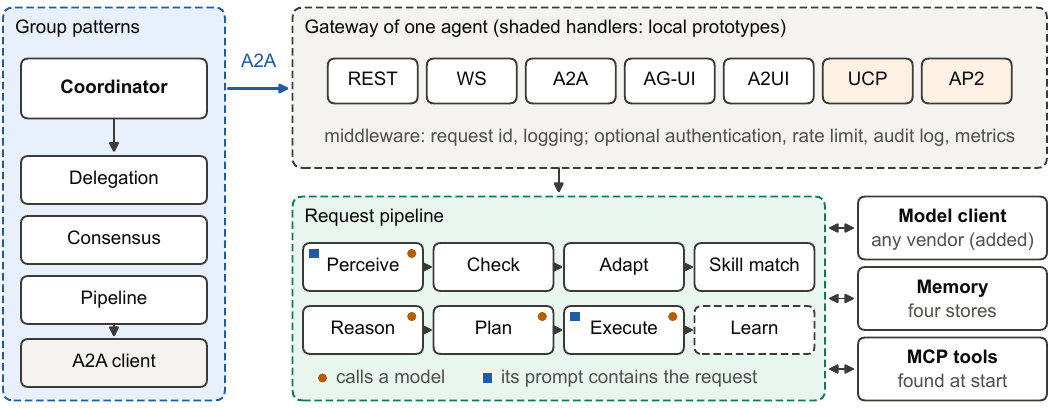}
\caption{The system as implemented at the studied revision: the gateway with its seven handlers, the request pipeline of eight phases, and the coordinator outside the agent, which applies a group pattern and reaches each member through the A2A client. Four phases call a model, and the prompts of two of these calls contain the text of the request: the perception call and the answer call of the execution phase, which receives nothing from the calls before it. ``Added'' marks the model client that we added.}
\label{fig:arch}
\end{figure*}

Figure~\ref{fig:arch} shows the architecture of the system, STEM-Agent, a TypeScript project of seven packages that we developed ourselves (\url{https://github.com/ashen-321/stem-agent}). A gateway mounts the protocol handlers in one server process and passes each request to the agent, which sends it through a request pipeline of eight phases. Groups of agents are formed outside the agent, by client code that applies one of three patterns and reaches each member over A2A. All statements in this section refer to one public revision, \texttt{b097eae}, and rest on a reading of the source of every package and on the test suite, which we ran without credentials (Table~\ref{tab:tests}).

\paragraph{Gateway and protocols.} The gateway mounts seven handlers: a REST interface, a WebSocket interface, A2A, the two user-interface protocols AG-UI and A2UI, and prototypes of a commerce protocol, UCP, and a payment protocol, AP2~\citep{ucp2026,ap22025}. The first five pass a request to the same agent and return its reply. On its \emph{reply path} the agent returns a complete reply; on its \emph{streaming path} it emits its progress and the reply as events and stores no episode (the record of a request and its outcome).

\begin{table}[t]
\centering\small
\setlength{\tabcolsep}{4pt}
\begin{tabular}{@{}lcl@{}}
\toprule
Phase & Calls & What the call receives \\
\midrule
Perceive & 1 & the user's text \\
Check & 0 & \\
Adapt & 0 & \\
Skill match & 0 & \\
Reason & 1 to 4 & intent label, complexity level, entity names \\
Plan & 0 or 1 & conclusion and steps of the reasoning phase \\
Execute & 1 & a fixed system message, the user's text \\
Learn & 0 & \\
\bottomrule
\end{tabular}
\caption{The eight phases of the request pipeline, the model calls of each for one request, and what the prompts of these calls contain besides instructions. The review call of Reflexion and the last call of a debate receive the output of the earlier reasoning calls instead. Only the answer call of the execution phase produces the reply.}
\label{tab:phases}
\end{table}

\paragraph{Request pipeline.} A request passes through the eight phases of Table~\ref{tab:phases}, which we call the request pipeline. \emph{Perceive} asks a small model for an intent label out of eight and a complexity level out of three; if the output does not parse as JSON, keyword rules take its place. It also extracts entities from the text: URLs, code blocks and numbers. \emph{Check} rejects a request whose intent is not allowed or whose text contains a forbidden phrase; both lists belong to a persona, which we describe below. \emph{Adapt} loads the caller profile and sets ten behavior parameters, six from caller or request signals and four to constants. \emph{Skill match} may replace the next two phases by a stored skill. \emph{Reason} selects one of four strategies by fixed rules, three of them named after published methods~\citep{wei2022chain,yao2023react,shinn2023reflexion}. Chain-of-thought and ReAct make one model call each. Reflexion makes two calls, a chain-of-thought call and a review of its output, and a debate between three perspectives makes up to four. The phase parses each output as JSON and uses a template in its place if the output is empty or does not parse. \emph{Plan} makes one model call that returns a list of steps, unless it finds a \emph{procedure}, the stored plan of an earlier request. From its second request on, an agent instance normally finds one and makes no planning call. \emph{Execute} runs the steps, where a step of type ``response'' makes one model call, and stores the plan as a procedure if every step succeeds. \emph{Learn} runs after the reply: it stores an episode, updates the profile and the skill statistics, and may create a skill.

The reply is the output of the last executed step, or the conclusion of the reasoning phase if that step returns nothing. For a response step, this output comes from a model call whose prompt consists of a fixed system message and the user's text. We refer to this call as the \emph{answer call} and to its prompt as the answer prompt. The outputs of the perception, reasoning and planning calls, the persona prompt, the profile and the retrieved memories are not part of the answer prompt, so the calls before the answer call supply no data to it. The reasoning and planning calls never see the user's text; before the answer call, only the perception call does. The earlier calls act on the reply as control, through the list of steps and through the checks that reject a request or skip a step. Their text becomes the reply only if the last step is of another type, fails or returns nothing; in the group runs, every reply was the output of an answer call. The perception call uses a small model of its own and all other calls one main model.

\paragraph{Caller profile and personas.} The A2A, AG-UI and A2UI handlers do not pass a caller identifier, so requests that arrive through them update no caller profile (Appendix~\ref{app:details}). None of the ten behavior parameters enters a prompt. The one with the largest effect is a confidence threshold: a plan step whose estimated confidence lies below it is skipped and reported as successful. A persona consists of a system prompt, lists of allowed intents and forbidden phrases, a preferred strategy, and values for the behavior parameters. The system prompt is prefixed to the perception, reasoning and planning prompts. The repository contains five personas: finance, healthcare, legal, research, and site reliability engineering (SRE). The legal persona names a strategy that the persona schema does not accept; it fails to load, and the server then runs without a persona and logs a warning.

\paragraph{Skills and memory.} Skills and tiered memory follow earlier agents~\citep{wang2023voyager,wang2024agentworkflowmemory,packer2023memgpt,sumers2024coala}. A skill has a trigger, a chain of tool calls or a list of text steps, and one of three maturity levels (progenitor, committed, mature). If the best-matching skill is committed or mature, its steps replace the reasoning and planning phases. Four of the five personas have starter skills that the server registers when it loads the persona, twelve in all. Seven of the twelve are committed or mature, all of them in the finance, healthcare and SRE personas. In the matching score, the points for the maturity level alone make the score positive, so a committed or mature skill matches every request (Appendix~\ref{app:results} gives the score). Skills that the agent creates itself are progenitors and are never applied. The memory stores are held in the server process and are not persistent, contrary to the repository's documentation (Appendix~\ref{app:details}).

\paragraph{Group patterns.} We call the client code that forms a group the coordinator. An \emph{agent proxy} wraps the A2A client and caches each member's agent card, the document in which an A2A agent describes itself. \emph{Delegation} splits a task with a function that the coordinator supplies and runs the parts in parallel. Each part goes to the first member whose card lists the required capability, or to the first member if none does. The pattern accepts a second function for combining the results but does not call it. \emph{Consensus} sends the same task to all members and counts the votes that another supplied function extracts from their replies. It reports success if the largest share of the votes reaches a threshold (one half by default); members that fail are left out of the count. The \emph{pipeline pattern} passes each member's reply to the next and stops at the first failure. The A2A client repeats a failed call up to three times after 0.5, 1 and 2~seconds, for any kind of error, and sets no time limit. The proxy starts a 30-second timer for every task but does not connect it to the request.

\paragraph{Changes made for this study.} For the paid runs we added a client for the Converse interface of the inference service Amazon Bedrock (\StClientLines{} lines). We also corrected the strategy name in the legal persona. These additions do not change what the system does with the output of a model, and in what follows ``the released code'' includes them. Two further changes are applied only where we say so. The \emph{timeout repair} (\StRepairTimeoutLines{} added lines) connects the proxy's timer to the request, makes the limit configurable, and stops the client from repeating a call that timed out or that the member answered with an error reply. The \emph{matching change} (\StRepairSkillLines{} added lines) uses the maturity level only to rank skills that have already matched and compares trigger patterns with the text of the request as well as with the intent label.

\section{Measurement Design}\label{sec:design}

\paragraph{Standard of evidence.} For each claim about the system we use the cheapest of three kinds of evidence that can decide it. \emph{Source reading} establishes what the code can and cannot do; \emph{probes without a model} run the repository's code without credentials, so that every phase follows its fixed rules; and \emph{paid runs} with real models are needed for accuracy and cost.

\paragraph{Tasks.} Apart from the split task below, the paid runs use \StNQ{} questions from the test split of MMLU-Pro~\citep{wang2024mmlupro}, a multiple-choice benchmark with up to ten options. We drew them with fixed seeds in \StNBatches{} disjoint batches of \StNQBatch{}, each with \StNPerDomainBatch{} questions from each of four subject areas, one for each of four personas: law (legal), health (healthcare), business and economics (finance), and computer science (research). Every agent receives the same prompt, which asks for a final line of the form ``ANSWER: letter''; we take this letter as the reply's answer.

\paragraph{Agents and models.} In the runs with groups and personas, an \emph{agent} is a pool of six instances of the system's agent class, one for each of the six parallel workers of its run, so that an instance serves one request at a time. Each instance runs behind its own gateway on a local port and is built as the default entry point builds it, with in-memory stores and without tools. We use three model configurations. \emph{Claude} uses Claude Haiku~5.5 for perception and Claude Sonnet~5.5 for all other calls, \emph{GPT} uses GPT-6.1 Terra and GPT-6.1 Sol in the same way, and \emph{Kimi} uses Kimi~K2.5 for all calls.

\paragraph{Runs.} The group runs use the system's consensus and pipeline pattern classes and its A2A client. In the \emph{three-vendor consensus}, three agents, one on each model configuration, answer every question; in the \emph{Claude consensus}, three Claude agents do. A member's vote is the answer that our code extracts from its reply. A \emph{review} is a pipeline pattern with two members: the first agent answers, and the second receives the question with this reply and our instruction to confirm or correct the answer. A Claude agent reviews a Claude agent in the \emph{Claude review} and a Kimi agent in the \emph{Kimi review}. In the \emph{persona run}, each question goes to a Claude agent with the persona of its subject area, built without starter skills. These five runs execute at the same time. In a separate run, the \emph{review without the reply}, a Claude agent receives the instruction and the question of the review while the reply is withheld.

\paragraph{Baselines.} We also send every question in one \emph{direct call} to the main model of each configuration, with the system message of the answer call. The direct call is our reference for cost in Tables~\ref{tab:single} and~\ref{tab:groups} and for an agent's accuracy in Table~\ref{tab:single}. An agent's answer call has the prompt of the direct call (Section~\ref{sec:system}), so for the accuracy of a group the direct call and the five Claude agents without a persona give six runs of one call, the \emph{six Claude runs}. These agents answer every question independently: one in the three-vendor consensus, three in the Claude consensus, and the first agent of the Claude review. We compare every group with the mean of the runs that none of its members produced, because a member's run is part of the group's own result, and refer to this baseline as a \emph{single Claude call}. The mean of the five agents is the \emph{average Claude agent}; for GPT there is one such agent, and for Kimi we use the mean of two. The five concurrent runs, the review without the reply and the direct calls use all three batches; the runs with skills (Section~\ref{sec:skills}) and the probe of the perception outputs (Section~\ref{sec:inside}) use the first.

\paragraph{Split task.} In the runs above every member receives the complete question. To measure a group whose members hold different information, we use the \StSplitN{} questions of MMLU-Pro that consist of two statements and whose answer is the pair of their truth values. In a pipeline pattern, a first Claude agent receives the first statement and judges it. A second Claude agent receives the second statement, the options and the first agent's reply, so neither agent can answer alone. For comparison, one direct call and one Claude agent receive the complete question.

\paragraph{Accounting and statistics.} Our harness logs every model call with the phase that issued it, which it recognizes by the system prompt, and with its tokens, its duration and its list price; costs are given in US cents per question. A reply without an answer counts as wrong, and so does a question for which a consensus reports no value. Intervals are 95\% percentile bootstrap intervals over questions with 2{,}000 resamples (200{,}000 for the split task), and differences are paired and computed before rounding. We report more than forty such intervals without a correction for multiple comparisons, so the contrasts are exploratory (details in Appendix~\ref{app:details}).

\paragraph{Probes without a model.} In the failure experiment, one member of each group pattern is a small server that serves an agent card and then misbehaves in one of five ways; the load test of the gateway is described in Appendix~\ref{app:details}.

\section{Results}\label{sec:results}

\begin{figure*}[t]
\centering
\includegraphics[width=\textwidth]{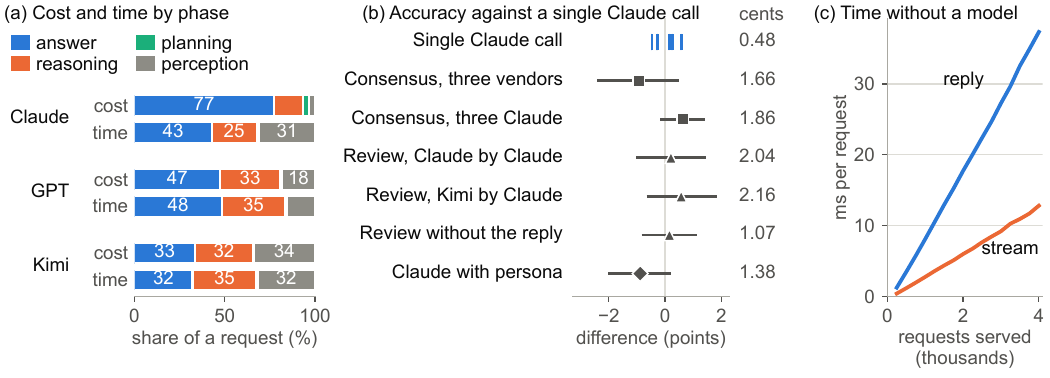}
\caption{(a)~Share of the list cost and of the model time of a request by phase, for the agent of each model configuration; only the answer call produces the reply. (b)~Paired difference in accuracy from a single Claude call on the \StNQ{} questions, with 95\% intervals, and list cost per question in cents (in the first row, that of the direct call); the ticks show the six Claude runs, two of which coincide. Every interval includes zero. (c)~Time per request without a model, which grows with the requests that an agent instance has served, on the reply path and on the streaming path.}
\label{fig:results}
\end{figure*}

Without a model, the gateway answers a request in \StStemRestP{} milliseconds at the median over REST and A2A, against about \StLatClaude{} seconds of model calls for a Claude agent. The processing time outside the model grows with the number of requests that an agent instance has served (Figure~\ref{fig:results}c and Appendix~\ref{app:results}).

\subsection{The Cost of a Request Inside One Agent}\label{sec:inside}

\begin{table}[t]
\centering\small
\setlength{\tabcolsep}{2.2pt}
\begin{tabular}{@{}lccc@{}}
\toprule
Per question & Claude & GPT & Kimi \\
\midrule
Accuracy, direct (\%) & 86.7 & 87.1 & 78.9 \\
Accuracy, agent (\%) & 87.2 & 86.4 & 79.5 \\
\quad difference & $+0.6$ & $-0.7$ & $+0.7$ \\
\quad 95\% interval & [$-0.3$, $+1.4$] & [$-1.8$, $+0.3$] & [$-0.8$, $+2.3$] \\
\midrule
Cost, direct (cents) & 0.48 & 0.22 & 0.20 \\
Cost, agent (cents) & 0.62 & 0.45 & 0.59 \\
\quad ratio & 1.3 & 2.1 & 2.9 \\
\midrule
Time, direct (s) & 4.1 & 5.2 & 8.0 \\
Time, agent (s) & 9.8 & 10.7 & 24.4 \\
\quad ratio & 2.4 & 2.1 & 3.1 \\
\midrule
Model calls, agent & 3.2 & 3.1 & 3.6 \\
Answer call, cost (\%) & 77 & 47 & 33 \\
Answer call, time (\%) & 43 & 48 & 32 \\
\bottomrule
\end{tabular}
\caption{One direct call to the main model (\emph{direct}) and the agent on the same models, per question; agent values are averages of five agents for Claude and of two for Kimi. Differences are paired, in points, and all three intervals include zero; differences and ratios are computed before rounding. Costs are list prices. The last two rows give the share of the answer call in the cost and model time of the agent.}
\label{tab:single}
\end{table}

An agent is not detectably more accurate than the direct call to its main model, but it costs \StAgentCostLo{} to \StAgentCostHi{} times as much and takes \StAgentLatLo{} to \StAgentLatHi{} times as long (Table~\ref{tab:single}). This is what Section~\ref{sec:system} leads us to expect, since the calls before the answer call contribute nothing to the content of the reply. The call logs agree: for each of the five Claude agents and the two Kimi agents of Table~\ref{tab:single}, the sorted input-token counts of its \StNQ{} answer calls are identical to those of the \StNQ{} direct calls to the same model. For the GPT agent they are identical except for \StTokenException{}, for which the service reported two input tokens (Appendix~\ref{app:details}). For accuracy, the direct call and an agent on the same model are therefore repeated runs of one call. Their differences in accuracy are \StAgentVsDirectClaude{}, \StAgentVsDirectGpt{} and \StAgentVsDirectKimi{} points, and all three intervals include zero. Repeated runs differ by similar amounts: the six Claude runs (Section~\ref{sec:design}) reach between \StSingleCallLo\% and \StSingleCallHi\%. Any two of the five agents give different answers on \StRepeatDisagree\% of the questions, on average over the ten pairs.

\begin{table*}[t]
\centering\small
\setlength{\tabcolsep}{4.2pt}
\begin{tabular}{@{}lclllccc@{}}
\toprule
 & Accuracy & Difference from a & \multicolumn{2}{c}{Inside the group} & Cost & Cost & Time \\
\cmidrule(lr){4-5}
Run & (\%) & single Claude call & reference (\%) & difference from it & (cents) & (ratio) & (s) \\
\midrule
Direct Claude call & 86.7 & & & & 0.48 & 1.0 & 4.1 \\
Average Claude agent & 87.2 & & & & 0.62 & 1.3 & 9.8 \\
\midrule
Consensus, three vendors & 86.3 & $-0.9$ [$-2.4$, $+0.5$] & best member, 86.9 & $-0.6$ [$-1.9$, $+0.6$] & 1.66 & 3.5 & 24.7 \\
Consensus, three Claude agents & 87.6 & $+0.6$ [$-0.2$, $+1.4$] & best member, 87.7 & $-0.1$ [$-0.9$, $+0.7$] & 1.86 & 3.9 & 11.3 \\
\midrule
Review, Claude by Claude & 87.3 & $+0.2$ [$-1.0$, $+1.5$] & first agent, 87.4 & $-0.1$ [$-1.5$, $+1.1$] & 2.04 & 4.3 & 25.6 \\
Review, Kimi by Claude & 87.7 & $+0.6$ [$-0.7$, $+1.9$] & first agent, 80.0 & $+7.7$ [$+5.4$, $+9.9$] & 2.16 & 4.5 & 40.3 \\
Review without the reply & 87.3 & $+0.2$ [$-0.8$, $+1.1$] &  &  & 1.07 & 2.2 & 13.1 \\
\midrule
Claude with persona & 86.3 & $-0.9$ [$-2.0$, $+0.2$] &  &  & 1.38 & 2.9 & 15.3 \\
\bottomrule
\end{tabular}
\caption{Consensus, review and persona runs on the 960 questions. The direct call and the five Claude agents are six runs of one call (Section~\ref{sec:inside}), the six Claude runs; each lower row is compared with the mean of the runs that none of its members produced. Differences are paired, in points, with 95\% intervals over the questions. Inside a group, the reference is the most accurate member of this run or the reply of the first agent before the review. A question without a consensus counts as wrong. Costs are list prices, with their ratio to the direct call; times are measured at the caller.}
\label{tab:groups}
\end{table*}

The answer call accounts for between \StAnswerCostKimi\% (Kimi) and \StAnswerCostClaude\% (Claude) of an agent's cost, and for less than half of its model time (Table~\ref{tab:single}, Figure~\ref{fig:results}a). The shares differ in part because some of the earlier calls return outputs that the system cannot use, without any error being reported.

The chain-of-thought call is one of them. It is the first reasoning call of a request under the chain-of-thought and the Reflexion strategy. The Claude agents selected one of these two strategies in \StClaudeRequests{} of their \StClaudeRequestsAll{} requests, and in each of them the call returned no text. To find the reason, we sent its prompt to the three main models \StProbeN{} times each, with the inference service's SDK and without our client. The service ended every call to the Claude model with the stop reason \texttt{content\_filtered} and without any output. The Kimi model returned its JSON inside a code fence in every call, which the reasoning phase's parser rejects. Only the outputs of the GPT model passed the parser.

The perception call of the Kimi configuration is another. In a probe with the \StNQBatch{} questions of the first batch, the outputs of the Claude and GPT perception models parsed as JSON in every case and those of the Kimi model in \StPerceptionKimiUsable{}. In \StPerceptionKimiProse{} cases the Kimi model began to solve the question instead of classifying it, and the perception phase then falls back on its keyword rules (Table~\ref{tab:outputs} and Appendix~\ref{app:results}). These two cases contribute to the lowest and the highest cost ratio: the Claude agent's chain-of-thought call returns no output and so costs little, whereas the Kimi agent's perception call, which solves the question, is \StKimiPerceptionCost\% of its cost (Table~\ref{tab:phasecost}).

\subsection{Consensus and Review}\label{sec:groups}

Neither consensus nor review is detectably more accurate than a single Claude call, and each costs \StGroupDirectRatioLo{} to \StGroupDirectRatioHi{} times as much as the direct call (Table~\ref{tab:groups} and Figure~\ref{fig:results}b). In these runs every member sees the complete question and has no tools, so they do not test whether a group can combine complementary information; the split task at the end of this section does. The intervals do not show that the differences are zero, but they bound them: for each of the four groups, a gain of more than \StGroupUpperMax{} points over a single Claude call lies outside the interval. Each group was run once on each question, so the intervals cover variation across questions only (by batch in Table~\ref{tab:batches}).

\paragraph{Consensus.} Neither consensus differs detectably from a single Claude call or from its most accurate member, which is chosen after the run. The three-vendor consensus reaches \StConsMixedAcc\% and the Claude consensus \StConsSameAcc\%, and the six Claude runs reach \StSingleCallLo\% to \StSingleCallHi\%. A vote among the three Claude agents has few answers to change: they give the same answer on \StConsSameUnanimous\% of the questions, and at least one of them is right on \StConsSameAny\%, \StConsSameAnyGap{} points more than a single Claude call. Because an agent's answer call has the prompt of the direct call, this consensus is also a vote over three runs of that call. Of the four groups, its interval comes closest to excluding zero: \StConsSameVsSingle{} points [\StConsSameVsSingleLo, \StConsSameVsSingleHi] against a single Claude call. In a variant in which a question without a consensus takes the answer of one member, the difference is at most \StConsSameTieVsSingle{} points, with an interval that excludes zero narrowly (Appendix~\ref{app:details}). The agents on three vendors agree on only \StConsMixedUnanimous\% of the questions, and at least one of them is right on \StConsMixedAny\%. A majority vote among them, however, is decided by the two stronger members whenever they agree, which they do on \StConsMixedStrongAgree{} of the \StNQ{} questions. On these questions the third vote cannot change the decision; in a replay of the saved calls, asking the third member only on the other \StGatedRest{} would have cost \StGatedSaving\% less (Appendix~\ref{app:details}).

\paragraph{Review.} We detect no gain from a review by an agent on the same models. In the Claude review, the accuracy is \StPipeSameSolver\% before the review and \StPipeSameAcc\% after it: the reviewer corrects \StPipeSameFixed{} wrong answers and makes \StPipeSameHarmed{} correct ones wrong. In the Kimi review, the accuracy rises from \StPipeCrossSolver\% to \StPipeCrossAcc\%, a gain of \StPipeCrossGainAbs{} points [\StPipeCrossGainLo, \StPipeCrossGainHi]: the reviewer corrects \StPipeCrossFixed{} answers and makes \StPipeCrossHarmed{} wrong. But this gain is measured against the first agent's reply. Against a single Claude call, the two reviews differ by \StPipeSameVsSingle{} and \StPipeCrossVsSingle{} points, and both intervals include zero (Table~\ref{tab:groups}); the Kimi review costs \StPipeCrossDirectRatio{} times as much as the direct call.

A review costs more than three times as much as one agent, although only two agents take part. The reviewer selects the chain-of-thought strategy for fewer than a tenth of the replies that it checks, and the costlier debate or Reflexion for the others (Appendix~\ref{app:results}).

\paragraph{Review without the reply.} The reviewer corrects the weaker agent by answering the question itself, and we detect no effect of reading the reply on its accuracy. With the reply withheld, the reviewer answers \StWithheldAcc\% of the questions correctly. With the reply shown, its accuracy differs from this by \StPipeSameShownVsWithheld{} points [\StPipeSameShownVsWithheldLo, \StPipeSameShownVsWithheldHi] in the Claude review and by \StPipeCrossShownVsWithheld{} points [\StPipeCrossShownVsWithheldLo, \StPipeCrossShownVsWithheldHi] in the Kimi review; both intervals include zero. Of the \StPipeCrossFixed{} Kimi answers that the review corrected, the reviewer answers \StPipeCrossFixedAlone{} correctly without the reply. Our instruction asks the reviewer to check the answer independently, which may favor this outcome; an instruction that only asks to verify the reply was not tested.

\paragraph{Split task.} The two agents combine their statements, and we detect no loss against a single call with both. With one statement given to each agent, the pipeline pattern answers \StSplitAcc\% of the \StSplitN{} questions correctly (Table~\ref{tab:split-task}). A single Claude call with the complete question answers \StSplitSingleAcc\%, on average over the direct call and the Claude agent that receive it, and the difference is \StSplitVsSingle{} points [\StSplitVsSingleLo, \StSplitVsSingleHi]. But the sample is small, current models answer these questions with few errors, and the interval does not exclude a loss of several points. The pipeline pattern costs \StSplitCents{} cents per question, \StSplitDirectRatio{} times as much as the direct call with the complete question (\StSplitDirectCents{} cents).

\subsection{Personas and Skills}\label{sec:skills}

\paragraph{Personas.} A persona raises the cost without a detectable gain in accuracy. A Claude agent with the persona of the subject area answers \StPersonaAcc\% of the questions correctly at \StPersonaCostRatio{} times the cost of the average Claude agent, which reaches \StAccClaude\%. No gain is expected, because the persona prompt is not part of the answer prompt. The higher cost comes mainly from the Reflexion strategy, which three of the four personas prefer and whose second call returns a long text. The lower accuracy is accounted for by \StPersonaNoAnswer{} replies that contain no answer: on the other \StPersonaRest{} questions, the agent with a persona reaches \StPersonaRestAcc\% and the average Claude agent \StPersonaRestAgentAcc\%. Of these replies, \StPersonaSkipped{} consist of the text of a skipped step and carry the status ``completed'', because the persona's confidence threshold lay above the confidence estimate for the plan's last step. Each is the first reply of an agent instance, the only one whose plan comes from a model call, so \StPersonaSkipped{} of the \StPersonaAgents{} agent instances of this run gave no answer to their first request. The remaining reply refuses the request (Appendix~\ref{app:details}).

\paragraph{Starter skills.} Starter skills are applied even when their tools are missing, and they then return no answer. We repeated the persona run with the starter skills registered, as the server registers them; no tool server was connected, since the repository contains none. Three personas (finance, SRE and healthcare) have starter skills that can be applied. In the released code, a starter skill was applied to \StStarterCaptured{} of their \StStarterN{} requests (\StStarterFinance{}, \StStarterSre{} and \StStarterHealth{} of \StNPerDomainBatch{}; Table~\ref{tab:starter}), and none of these requests returned an answer. The system's own statistics do not show this failure. The finance skill for market analysis returned no answer in its \StFinanceSkillSelected{} uses, \StFinanceSkillCompleted{} of which carry the status ``completed'', and it was promoted from committed to mature and ended the run with a recorded success rate of \StFinanceSkillRate\%. A starter skill received the first requests of a run and, with the finance persona, every request that contains a number; later requests matched a skill that the agent had created itself, which is not applied (Appendix~\ref{app:results}).

\paragraph{Matching on the text of the request.} After the matching change (Section~\ref{sec:system}), a request that matches a skill omits the reasoning and planning phases and makes two model calls. This skill path costs \StSkillRepSaveLo{} to \StSkillRepSaveHi\% less than the full request pipeline, with both attempts counted for the \StShortcutCut{} requests that the timeout repair cut off, and we detect no change in accuracy. The change does not stop starter skills from being applied without their tools (Appendix~\ref{app:results}).

\subsection{Failure of a Member}\label{sec:robust}

\begin{table}[t]
\centering\small
\setlength{\tabcolsep}{3.2pt}
\begin{tabular}{@{}lllrr@{}}
\toprule
 & Replies in & Pipeline, & \multicolumn{2}{c}{Delay (s)} \\
\cmidrule(l){4-5}
Faulty member & consensus & delegation & released & repair \\
\midrule
Refuses connections & 2 of 3 & fail & 3.5 & 3.5 \\
Returns HTTP 500 & 2 of 3 & fail & 3.5 & 3.5 \\
Returns an error reply & 2 of 3 & fail & 3.5 & 0.0 \\
Replies after 3\,s & 3 of 3 & complete & 3.0 & 3.0 \\
Silent for 6\,s & 2 of 3 & fail & 27.5 & 27.5 \\
Silent for 40\,s & 2 of 3 & fail & 163.6 & 30.0 \\
\bottomrule
\end{tabular}
\caption{One faulty member in a group: the replies that a consensus of three counts, the outcome of a pipeline pattern and of a delegation, and the delay until a pattern returns, for the released code and with the timeout repair (limit 30 seconds). Outcomes are the same for both, and delays are the same for all patterns.}
\label{tab:fault}
\end{table}

When one member fails, a consensus of three continues with the two members that reply, whereas a pipeline pattern stops and a delegation returns an incomplete result (Table~\ref{tab:fault}). In every pattern the group first waits for the A2A client's retries. For a member that refuses connections or returns an error, this takes \StDownReleased{} seconds; a member that returns an error receives the same task four times. A member that accepts a task, stays silent and then drops the connection holds the group for about four times the length of its silence plus \StDownReleased{} seconds. A silence of 40 seconds delays the group by \StStallLongReleased{} seconds, so the 30-second timer in the proxy has no effect.

The success that a consensus reports after a failure does not mean that the remaining members agree, because the threshold of one half is applied to the members that reply. We tested this with members that return fixed answers (Table~\ref{tab:split}). A group that had lost one member reported success although the two others disagreed, and it returned the answer of the member that comes first in the list.

Routing by capability, on which a delegation relies, fails with default agents. An agent card lists an agent's tools as its capabilities, so an agent without tools lists none, and in a group of two such agents all three parts of a task went to the first.

With the timeout repair and its default limit of 30 seconds, the member that stays silent for 40 seconds is abandoned after \StStallLongRepaired{} seconds, and an error reply from a member is passed on at once. Yet the default limit is too short for some ordinary requests. In the skill runs of Section~\ref{sec:skills} it cut off \StCutOff{} requests, \StShortcutCut{} on the skill path and \StStarterRepCut{} to agents with a persona, all of which returned a reply when repeated with a limit of ten minutes (Appendix~\ref{app:details}).

\section{Discussion and Limitations}\label{sec:discussion}

\paragraph{Collaboration and its cost.} Where every member had the complete question, we detect no gain of a group over what its most accurate member reached alone. A consensus passes no data between its members: a vote among three agents on the same models could change the result on only a few questions, and a vote among agents of different strength was mostly decided by the stronger ones. A review passes the first agent's reply, but of the two reviews only that of the weaker agent raised accuracy, and the reviewer was not detectably less accurate without the reply. The gain therefore came from the stronger model, and we detect no contribution of the exchange between the agents. This is consistent with controlled studies of voting~\citep{chen2024more}, of debate~\citep{smit2024should} and of coordination among agents~\citep{kim2025scaling}. Only in the split task did the second agent need the first agent's reply; there we detect no loss against a single call with the complete question, at \StSplitDirectRatio{} times the cost of the direct call. Depending on the models, \StOutsideLo\% to \StOutsideHi\% of a request's cost is spent on calls whose output is not part of the answer prompt, and every member of a group incurs this cost again, whereas protocol handling takes milliseconds.

\paragraph{Reporting on agent systems.} We recommend that a report on an agent system name the components that contribute to the prompt that produces the reply and give cost and latency per phase. It should also compare a review with the reviewer alone and include at least one experiment in which a member of a group fails. The repository's unit tests did not show what this system leaves disconnected. The text of the reasoning phase and the persona prompt do not enter the answer prompt, and the caller profile is not updated on the A2A path. The agent proxy's timer is not connected to the request, and the skills that the agent creates are not applied. We found these disconnected parts by reading the source, and runs or probes confirmed all but the caller profile, which our runs did not exercise. Some failures were not reported either: the chain-of-thought call failed without an error with two of our three model configurations, and the consensus pattern reports success for members that disagree.

\paragraph{Limitations.} We studied one system at one revision; other implementations of the same architecture may behave differently. The paid runs use one family of tasks, multiple-choice questions without tools, on which current models are already accurate. The split task divides a question by construction and has \StSplitN{} questions; tasks that require tools or long interactions were not measured. The comparisons are also of limited precision: on the \StNQ{} questions, the intervals of the paired differences are about \StCiWidthLo{} to \StCiWidthHi{} points wide, so an effect of about one point can go undetected. Every group was run once on each question, although repeated runs of one agent differ on \StRepeatDisagree\% of the questions, and the differences vary between the batches (Table~\ref{tab:batches}).

Without tools and without a caller identifier on the A2A path, the tool layer, the semantic memory, the retrieval ranker and the caller profile were not exercised. Delegation was not scored, because it gives every part of a task to the first of several default agents. The members of our groups had no personas, so groups of agents with different personas were not measured, and no review was made by an agent on a weaker model than the first agent. None of the three model configurations is the system's default, which could not be measured (Appendix~\ref{app:details}). The models are the versions that one inference service offered in November 2026, and the cost ratios depend on which of their outputs the system could use. MMLU-Pro is public and may be in the training data of the models, which affects absolute accuracies more than comparisons. Rates that depend on an instance's first request, such as the share of replies that consist of a skipped step, hold only for short-lived instances: an agent instance answers about fifty questions in a group run and about \StInstanceQuestionsPersona{} in the persona run.

\section{Conclusion}

We described a multi-protocol agent system from its source and measured the cost of its gateway, request pipeline and group patterns and the accuracy of its groups. On \StNQ{} multiple-choice questions without tools, we detected no gain in accuracy for an agent over the direct call to its model, or for a consensus or a review over a single Claude call, although an agent cost \StAgentCostLo{} to \StAgentCostHi{} times as much as the direct call and the groups \StGroupDirectRatioLo{} to \StGroupDirectRatioHi{} times as much. The calls that an agent makes before its answer call pass no text to that call, a vote among agents on the same models could change few answers, and a reviewer on a stronger model corrected a weaker agent but was not detectably less accurate without the reply. A failed or silent member is handled by retries without a time limit, and the status that the consensus pattern returns does not show whether its members agreed. Tasks that require tools were not measured. The one task in which two agents held different information is small, and whether a group gains where a single call cannot be given the information or the tools is untested.

\section*{Ethical Statement}
The caller profile stores signals about the behavior of individual users. The code contains a function that deletes a caller's profile, sessions and episodes, but no interface exposes it. The healthcare and legal personas restrict the agent by lists of forbidden phrases that are matched as substrings; they have not been reviewed by experts in these fields and should not be relied on. Our experiments involved no human subjects and no personal data.

\bibliography{stem_agent_wmac27}

\begin{thebibliography}{39}
\providecommand{\natexlab}[1]{#1}

\bibitem[{{A2A Project}(2025)}]{a2a2025spec}
{A2A Project}. 2025.
\newblock {Agent2Agent} ({A2A}) Protocol Specification, Version 0.3.0.
\newblock https://a2a-protocol.org/v0.3.0/specification/.

\bibitem[{{AG-UI Protocol}(2025)}]{agui2025}
{AG-UI Protocol}. 2025.
\newblock {AG-UI}: The Agent-User Interaction Protocol.
\newblock https://github.com/ag-ui-protocol/ag-ui.

\bibitem[{{Anthropic}(2024)}]{anthropic2024mcp}
{Anthropic}. 2024.
\newblock Introducing the {Model Context Protocol}.
\newblock https://www.anthropic.com/news/model-context-protocol.

\bibitem[{Cemri et~al.(2025)Cemri, Pan, Yang, Agrawal, Chopra, Tiwari, Keutzer,
  Parameswaran, Klein, Ramchandran, Zaharia, Gonzalez, and
  Stoica}]{cemri2025why}
Cemri, M.; Pan, M.~Z.; Yang, S.; Agrawal, L.~A.; Chopra, B.; Tiwari, R.;
  Keutzer, K.; Parameswaran, A.; Klein, D.; Ramchandran, K.; Zaharia, M.;
  Gonzalez, J.~E.; and Stoica, I. 2025.
\newblock Why Do Multi-Agent {LLM} Systems Fail?
\newblock In \emph{Advances in Neural Information Processing Systems},
  volume~38, 135676--135729.

\bibitem[{Chen et~al.(2024)Chen, Davis, Hanin, Bailis, Stoica, Zaharia, and
  Zou}]{chen2024more}
Chen, L.; Davis, J.~Q.; Hanin, B.; Bailis, P.; Stoica, I.; Zaharia, M.; and
  Zou, J. 2024.
\newblock Are More {LLM} Calls All You Need? {T}owards the Scaling Properties
  of Compound {AI} Systems.
\newblock In \emph{Advances in Neural Information Processing Systems},
  volume~37, 45767--45790.

\bibitem[{{CrewAI}(2023)}]{crewai2023}
{CrewAI}. 2023.
\newblock {CrewAI}: Framework for Orchestrating Role-Playing, Autonomous {AI}
  Agents.
\newblock https://github.com/crewAIInc/crewAI.

\bibitem[{Du et~al.(2024)Du, Li, Torralba, Tenenbaum, and
  Mordatch}]{du2024improving}
Du, Y.; Li, S.; Torralba, A.; Tenenbaum, J.~B.; and Mordatch, I. 2024.
\newblock Improving Factuality and Reasoning in Language Models through
  Multiagent Debate.
\newblock In \emph{Proceedings of the 41st International Conference on Machine
  Learning}, 11733--11763.

\bibitem[{Ehtesham et~al.(2025)Ehtesham, Singh, Gupta, and
  Kumar}]{ehtesham2025survey}
Ehtesham, A.; Singh, A.; Gupta, G.~K.; and Kumar, S. 2025.
\newblock A Survey of Agent Interoperability Protocols: {Model Context
  Protocol} ({MCP}), {Agent Communication Protocol} ({ACP}), {Agent-to-Agent
  Protocol} ({A2A}), and {Agent Network Protocol} ({ANP}).
\newblock \emph{arXiv preprint arXiv:2505.02279}.

\bibitem[{Gao et~al.(2025)Gao, Li, Liu, Yu, Wang, Lin, and Lai}]{gao2025single}
Gao, M.; Li, Y.; Liu, B.; Yu, Y.; Wang, P.; Lin, C.-Y.; and Lai, F. 2025.
\newblock Single-agent or Multi-agent Systems? Why Not Both?
\newblock \emph{arXiv preprint arXiv:2505.18286}.

\bibitem[{{Google}(2025{\natexlab{a}})}]{a2ui2025}
{Google}. 2025{\natexlab{a}}.
\newblock {A2UI}: Agent-to-User Interface.
\newblock https://github.com/a2ui-project/a2ui.

\bibitem[{{Google}(2025{\natexlab{b}})}]{ap22025}
{Google}. 2025{\natexlab{b}}.
\newblock Agent Payments Protocol ({AP2}).
\newblock https://github.com/google-agentic-commerce/AP2.

\bibitem[{Guo et~al.(2024)Guo, Chen, Wang, Chang, Pei, Chawla, Wiest, and
  Zhang}]{guo2024survey}
Guo, T.; Chen, X.; Wang, Y.; Chang, R.; Pei, S.; Chawla, N.~V.; Wiest, O.; and
  Zhang, X. 2024.
\newblock Large Language Model based Multi-Agents: A Survey of Progress and
  Challenges.
\newblock In \emph{Proceedings of the Thirty-Third International Joint
  Conference on Artificial Intelligence}, 8048--8057.

\bibitem[{Hong et~al.(2024)Hong, Zhuge, Chen, Zheng, Cheng, Zhang, Wang, Wang,
  Yau, Lin, Zhou, Ran, Xiao, Wu, and Schmidhuber}]{hong2023metagpt}
Hong, S.; Zhuge, M.; Chen, J.; Zheng, X.; Cheng, Y.; Zhang, C.; Wang, J.; Wang,
  Z.; Yau, S. K.~S.; Lin, Z.; Zhou, L.; Ran, C.; Xiao, L.; Wu, C.; and
  Schmidhuber, J. 2024.
\newblock {MetaGPT}: Meta Programming for A Multi-Agent Collaborative
  Framework.
\newblock In \emph{International Conference on Learning Representations
  ({ICLR})}, 23247--23275.

\bibitem[{Kapoor et~al.(2025)Kapoor, Stroebl, Siegel, Nadgir, and
  Narayanan}]{kapoor2024agents}
Kapoor, S.; Stroebl, B.; Siegel, Z.~S.; Nadgir, N.; and Narayanan, A. 2025.
\newblock {AI} Agents That Matter.
\newblock \emph{Transactions on Machine Learning Research}.

\bibitem[{Kim et~al.(2026)Kim, Gu, Park, Park, Schmidgall, Heydari, Yan, Zhang,
  Zhuang, Liu, Malhotra, Liang, Park, Yang, Xu, Du, Patel, Althoff, McDuff, and
  Liu}]{kim2025scaling}
Kim, Y.; Gu, K.; Park, C.; Park, C.; Schmidgall, S.; Heydari, A.~A.; Yan, Y.;
  Zhang, Z.; Zhuang, Y.; Liu, Y.; Malhotra, M.; Liang, P.~P.; Park, H.~W.;
  Yang, Y.; Xu, X.; Du, Y.; Patel, S.; Althoff, T.; McDuff, D.; and Liu, X.
  2026.
\newblock Capable Language Models Can Outgrow the Benefits of Collaboration.
\newblock \emph{Nature Machine Intelligence}, 8(7): 1157--1172.
\newblock Preprint: ``Towards a Science of Scaling Agent Systems,''
  arXiv:2512.08296.

\bibitem[{{LangChain}(2024)}]{langgraph2024}
{LangChain}. 2024.
\newblock {LangGraph}: Building Stateful, Multi-Actor Applications with {LLM}s.
\newblock https://github.com/langchain-ai/langgraph.

\bibitem[{Li et~al.(2023)Li, Hammoud, Itani, Khizbullin, and
  Ghanem}]{li2023camel}
Li, G.; Hammoud, H. A. A.~K.; Itani, H.; Khizbullin, D.; and Ghanem, B. 2023.
\newblock {CAMEL}: Communicative Agents for ``Mind'' Exploration of Large
  Language Model Society.
\newblock In \emph{Advances in Neural Information Processing Systems},
  volume~36, 51991--52008.

\bibitem[{Li et~al.(2024)Li, Zhang, Yu, Fu, and Ye}]{li2024more}
Li, J.; Zhang, Q.; Yu, Y.; Fu, Q.; and Ye, D. 2024.
\newblock More Agents Is All You Need.
\newblock \emph{Transactions on Machine Learning Research}.

\bibitem[{Liu et~al.(2024)Liu, Yu, Zhang, Xu, Lei, Lai, Gu, Ding, Men, Yang,
  Zhang, Deng, Zeng, Du, Zhang, Shen, Zhang, Su, Sun, Huang, Dong, and
  Tang}]{liu2023agentbench}
Liu, X.; Yu, H.; Zhang, H.; Xu, Y.; Lei, X.; Lai, H.; Gu, Y.; Ding, H.; Men,
  K.; Yang, K.; Zhang, S.; Deng, X.; Zeng, A.; Du, Z.; Zhang, C.; Shen, S.;
  Zhang, T.; Su, Y.; Sun, H.; Huang, M.; Dong, Y.; and Tang, J. 2024.
\newblock {AgentBench}: Evaluating {LLM}s as Agents.
\newblock In \emph{International Conference on Learning Representations
  ({ICLR})}, 52989--53046.

\bibitem[{Mialon et~al.(2024)Mialon, Fourrier, Swift, Wolf, LeCun, and
  Scialom}]{mialon2023gaia}
Mialon, G.; Fourrier, C.; Swift, C.; Wolf, T.; LeCun, Y.; and Scialom, T. 2024.
\newblock {GAIA}: A Benchmark for General {AI} Assistants.
\newblock In \emph{International Conference on Learning Representations
  ({ICLR})}, 9025--9049.

\bibitem[{{Model Context Protocol}(2025)}]{mcp2025spec}
{Model Context Protocol}. 2025.
\newblock {Model Context Protocol} Specification, Version 2025-11-25.
\newblock https://modelcontextprotocol.io/specification/2025-11-25.

\bibitem[{Packer et~al.(2023)Packer, Wooders, Lin, Fang, Patil, Stoica, and
  Gonzalez}]{packer2023memgpt}
Packer, C.; Wooders, S.; Lin, K.; Fang, V.; Patil, S.~G.; Stoica, I.; and
  Gonzalez, J.~E. 2023.
\newblock {MemGPT}: Towards {LLM}s as Operating Systems.
\newblock \emph{arXiv preprint arXiv:2310.08560}.

\bibitem[{Qian et~al.(2025)Qian, Xie, Wang, Liu, Zhu, Xia, Dang, Du, Chen,
  Yang, Liu, and Sun}]{qian2025scaling}
Qian, C.; Xie, Z.; Wang, Y.; Liu, W.; Zhu, K.; Xia, H.; Dang, Y.; Du, Z.; Chen,
  W.; Yang, C.; Liu, Z.; and Sun, M. 2025.
\newblock Scaling Large Language Model-based Multi-Agent Collaboration.
\newblock In \emph{International Conference on Learning Representations
  ({ICLR})}, 41488--41505.

\bibitem[{Shinn et~al.(2023)Shinn, Cassano, Gopinath, Narasimhan, and
  Yao}]{shinn2023reflexion}
Shinn, N.; Cassano, F.; Gopinath, A.; Narasimhan, K.; and Yao, S. 2023.
\newblock Reflexion: Language Agents with Verbal Reinforcement Learning.
\newblock In \emph{Advances in Neural Information Processing Systems},
  volume~36, 8634--8652.

\bibitem[{Smit et~al.(2024)Smit, Grinsztajn, Duckworth, Barrett, and
  Pretorius}]{smit2024should}
Smit, A.; Grinsztajn, N.; Duckworth, P.; Barrett, T.~D.; and Pretorius, A.
  2024.
\newblock Should we be going {MAD}? A Look at Multi-Agent Debate Strategies for
  {LLM}s.
\newblock In \emph{Proceedings of the 41st International Conference on Machine
  Learning}, 45883--45905.

\bibitem[{Sumers et~al.(2024)Sumers, Yao, Narasimhan, and
  Griffiths}]{sumers2024coala}
Sumers, T.~R.; Yao, S.; Narasimhan, K.; and Griffiths, T.~L. 2024.
\newblock Cognitive Architectures for Language Agents.
\newblock \emph{Transactions on Machine Learning Research}.

\bibitem[{{UCP Authors}(2026)}]{ucp2026}
{UCP Authors}. 2026.
\newblock Universal Commerce Protocol ({UCP}).
\newblock https://github.com/Universal-Commerce-Protocol/ucp.

\bibitem[{Wang et~al.(2024{\natexlab{a}})Wang, Xie, Jiang, Mandlekar, Xiao,
  Zhu, Fan, and Anandkumar}]{wang2023voyager}
Wang, G.; Xie, Y.; Jiang, Y.; Mandlekar, A.; Xiao, C.; Zhu, Y.; Fan, L.; and
  Anandkumar, A. 2024{\natexlab{a}}.
\newblock Voyager: An Open-Ended Embodied Agent with Large Language Models.
\newblock \emph{Transactions on Machine Learning Research}.

\bibitem[{Wang et~al.(2025{\natexlab{a}})Wang, Wang, Athiwaratkun, Zhang, and
  Zou}]{wang2024mixture}
Wang, J.; Wang, J.; Athiwaratkun, B.; Zhang, C.; and Zou, J.
  2025{\natexlab{a}}.
\newblock Mixture-of-Agents Enhances Large Language Model Capabilities.
\newblock In \emph{International Conference on Learning Representations
  ({ICLR})}, 33944--33963.

\bibitem[{Wang et~al.(2024{\natexlab{b}})Wang, Wang, Su, Tong, and
  Song}]{wang2024rethinking}
Wang, Q.; Wang, Z.; Su, Y.; Tong, H.; and Song, Y. 2024{\natexlab{b}}.
\newblock Rethinking the Bounds of {LLM} Reasoning: Are Multi-Agent Discussions
  the Key?
\newblock In \emph{Proceedings of the 62nd Annual Meeting of the Association
  for Computational Linguistics}, 6106--6131.

\bibitem[{Wang et~al.(2023)Wang, Wei, Schuurmans, Le, Chi, Narang, Chowdhery,
  and Zhou}]{wang2023selfconsistency}
Wang, X.; Wei, J.; Schuurmans, D.; Le, Q.; Chi, E.~H.; Narang, S.; Chowdhery,
  A.; and Zhou, D. 2023.
\newblock Self-Consistency Improves Chain of Thought Reasoning in Language
  Models.
\newblock In \emph{International Conference on Learning Representations
  ({ICLR})}.

\bibitem[{Wang et~al.(2024{\natexlab{c}})Wang, Ma, Zhang, Ni, Chandra, Guo,
  Ren, Arulraj, He, Jiang, Li, Ku, Wang, Zhuang, Fan, Yue, and
  Chen}]{wang2024mmlupro}
Wang, Y.; Ma, X.; Zhang, G.; Ni, Y.; Chandra, A.; Guo, S.; Ren, W.; Arulraj,
  A.; He, X.; Jiang, Z.; Li, T.; Ku, M.; Wang, K.; Zhuang, A.; Fan, R.; Yue,
  X.; and Chen, W. 2024{\natexlab{c}}.
\newblock {MMLU-Pro}: A More Robust and Challenging Multi-Task Language
  Understanding Benchmark.
\newblock In \emph{Advances in Neural Information Processing Systems},
  volume~37, 95266--95290.

\bibitem[{Wang et~al.(2025{\natexlab{b}})Wang, Mao, Fried, and
  Neubig}]{wang2024agentworkflowmemory}
Wang, Z.~Z.; Mao, J.; Fried, D.; and Neubig, G. 2025{\natexlab{b}}.
\newblock Agent Workflow Memory.
\newblock In \emph{Proceedings of the 42nd International Conference on Machine
  Learning}, 63897--63911.

\bibitem[{Wei et~al.(2022)Wei, Wang, Schuurmans, Bosma, Ichter, Xia, Chi, Le,
  and Zhou}]{wei2022chain}
Wei, J.; Wang, X.; Schuurmans, D.; Bosma, M.; Ichter, B.; Xia, F.; Chi, E.~H.;
  Le, Q.~V.; and Zhou, D. 2022.
\newblock Chain-of-Thought Prompting Elicits Reasoning in Large Language
  Models.
\newblock In \emph{Advances in Neural Information Processing Systems},
  volume~35, 24824--24837.

\bibitem[{Wu et~al.(2024)Wu, Bansal, Zhang, Wu, Li, Zhu, Jiang, Zhang, Zhang,
  Liu, Awadallah, White, Burger, and Wang}]{wu2023autogen}
Wu, Q.; Bansal, G.; Zhang, J.; Wu, Y.; Li, B.; Zhu, E.; Jiang, L.; Zhang, X.;
  Zhang, S.; Liu, J.; Awadallah, A.~H.; White, R.~W.; Burger, D.; and Wang, C.
  2024.
\newblock {AutoGen}: Enabling Next-Gen {LLM} Applications via Multi-Agent
  Conversations.
\newblock In \emph{First Conference on Language Modeling ({COLM})}.

\bibitem[{Yang et~al.(2025)Yang, Chai, Song, Qi, Wen, Li, Liao, Hu, Lin, Chang,
  Liu, Wen, Yu, and Zhang}]{yang2025protocols}
Yang, Y.; Chai, H.; Song, Y.; Qi, S.; Wen, M.; Li, N.; Liao, J.; Hu, H.; Lin,
  J.; Chang, G.; Liu, W.; Wen, Y.; Yu, Y.; and Zhang, W. 2025.
\newblock A Survey of {AI} Agent Protocols.
\newblock \emph{arXiv preprint arXiv:2504.16736}.

\bibitem[{Yao et~al.(2025)Yao, Shinn, Razavi, and Narasimhan}]{yao2024taubench}
Yao, S.; Shinn, N.; Razavi, P.; and Narasimhan, K. 2025.
\newblock {$\tau$-bench}: A Benchmark for Tool-Agent-User Interaction in
  Real-World Domains.
\newblock In \emph{International Conference on Learning Representations
  ({ICLR})}, 9965--10017.

\bibitem[{Yao et~al.(2023)Yao, Zhao, Yu, Du, Shafran, Narasimhan, and
  Cao}]{yao2023react}
Yao, S.; Zhao, J.; Yu, D.; Du, N.; Shafran, I.; Narasimhan, K.; and Cao, Y.
  2023.
\newblock {ReAct}: Synergizing Reasoning and Acting in Language Models.
\newblock In \emph{International Conference on Learning Representations
  ({ICLR})}.

\bibitem[{Zhang et~al.(2025)Zhang, Yue, Li, Yun, Wan, Wang, Cheng, Yu, and
  Chen}]{zhang2025cut}
Zhang, G.; Yue, Y.; Li, Z.; Yun, S.; Wan, G.; Wang, K.; Cheng, D.; Yu, J.~X.;
  and Chen, T. 2025.
\newblock Cut the Crap: An Economical Communication Pipeline for {LLM}-based
  Multi-Agent Systems.
\newblock In \emph{International Conference on Learning Representations
  ({ICLR})}, 75389--75428.

\end{thebibliography}

\appendix

\section{Experimental Details}\label{app:details}

\paragraph{Revision and environment.} The system was built from its public repository at the studied revision, with Node.js~22 on a laptop computer. We keep three copies of the code apart: the repository as it is, the copy with the added model client, which the agent accepts through a new, optional constructor argument, and the copy that also contains the timeout repair and the matching change. Probes without a model run on the first copy, paid runs on the second, and results for the two changes on the third. Every reported run was made with sleep disabled or was checked against the laptop's power log; an idle sleep interrupted two runs, which are described below.

\begin{table}[t]
\centering\small
\setlength{\tabcolsep}{4pt}
\begin{tabular}{@{}lllrr@{}}
\toprule
Config. & Used for & Model & In & Out \\
\midrule
Claude & perception & Claude Haiku 5.5 & 0.10 & 0.50 \\
Claude & all other calls & Claude Sonnet 5.5 & 2.00 & 10.00 \\
GPT & perception & GPT-6.1 Terra & 1.00 & 5.00 \\
GPT & all other calls & GPT-6.1 Sol & 2.00 & 10.00 \\
Kimi & all calls & Kimi K2.5 & 0.60 & 3.00 \\
\bottomrule
\end{tabular}
\caption{Models of the three configurations and their list prices in US dollars per million input and output tokens.}
\label{tab:models}
\end{table}

\paragraph{Models and prices.} Table~\ref{tab:models} lists the models and their list prices. All models were called through the Converse interface of Amazon Bedrock in November 2026, the Claude and GPT models through global inference profiles, whose prices the table gives. The system's configuration file names Claude Haiku~4.5 for perception and Claude Sonnet~4.5 as the default model. The service rejected both identifiers, as written there, as invalid. With the identifier corrected, Sonnet~4.5 was a legacy model that our account could not call, so the default configuration could not be measured. A newer model of the third vendor, Kimi~K3.1, could not be used from our account: the service answered short single requests with a throttling error. The phases of the system set a temperature for the perception, reasoning and planning calls. The Claude and GPT models reject this setting, and the client then repeats the call without it and omits it from then on. The answer call sets no temperature; the repository's client would send the configured default of 0.7 in this case, and ours sends none, as does the direct call. The client sets no time limit on a model call. We tuned no parameter of the system: apart from the settings named here and in Section~\ref{sec:design}, the agents run with the defaults of the released code, among them a limit of 4{,}096 output tokens per call, which the direct calls use as well.

\paragraph{Questions and prompt.} The questions were drawn from the test split of MMLU-Pro as distributed on 16 November 2026: the first batch with one seed, and the second and third with another seed from the questions that the first does not contain. In every batch, the area of business and economics has 40 questions of each of the two subjects. Every question is sent as follows, with the options lettered from A.
\begin{quote}
Answer the following multiple-choice question.

Question: \ldots{}\\
Options:\\
A. \ldots{}

Work it out, then finish with one last line in exactly this form: ANSWER: \textless letter from A to J\textgreater
\end{quote}
For a question with fewer than ten options, the range of letters ends with the letter of its last option. The answer is the letter of the last line of this form in the reply. In a review, the second agent receives the instruction to check the answer of a colleague independently, followed by the same question and the reply of the first agent up to a length of 6{,}000 characters. The task ends with the request to confirm or correct the answer and to finish with the same line. The cut at 6{,}000 characters removed the end of \StPipeCrossCut{} of the Kimi agent's replies, including their answer line, and of none of the Claude agent's. In the review without the reply, the text ``(The colleague's answer is not available.)'' stands in the place of the reply. In the split task, the first agent is told that it shares a question of two statements with a colleague, receives the first statement, and is asked to finish with a line of the form ``VERDICT: True'' or ``VERDICT: False''. The second agent receives the second statement, the options and the reply of the first, cut at the same length, and is asked to judge its statement, to combine its verdict with that of the colleague, and to finish with the answer line.

\paragraph{Runs.} Each group has agents of its own, and the limits of the cost guardrail are raised, so that it cannot alter a reply. The first batch was run on 16 November 2026 and the other two on 18 November, each with new agent instances; Table~\ref{tab:batches} gives the results by batch. The review without the reply and the split task were run after these runs, with six and three workers for each run. The proxies of the paid runs make no retries, so that a retry cannot hide an error; the failure experiment uses the default of three. In the skill runs of Section~\ref{sec:skills}, one agent instance per persona or model configuration serves four requests at a time. The default limit of the timeout repair cut off \StShortcutCut{} requests of the run with the matching skill and \StStarterRepCut{} requests to agents with a persona. We repeated these \StCutOff{} requests with a limit of ten minutes; all returned a reply, \StCutOffAnswered{} of them with an answer. Table~\ref{tab:shortcut} gives the skill path without and with these repeats.

\paragraph{Events in the five runs.} Of the \StGroupCalls{} model calls of the two consensus runs, the two reviews and the persona run, \StLlmErrors{} failed. Both were perception calls of the Claude member of the three-vendor consensus that could not resolve the address of the inference service from our computer; the perception phase then used its keyword rules, and both requests returned an answer. In the persona run, \StPersonaSkipped{} of the \StPersonaAgents{} agent instances (four personas, six workers and three batches) gave a first reply that consists of the text of a skipped step. In one of them, an earlier step of the plan had made the answer call, and the reply is the text of the skipped last step all the same. One request of the persona run was refused with the status ``failed'', because the perception call gave a finance question an intent label that the finance persona does not allow.

\paragraph{Votes and baseline.} The coordinator gives the patterns two functions, one that extracts a vote from a reply and one that builds the next member's task; both are ours. For a consensus, a member's vote is its answer, and a reply without an answer votes for ``none''. The pattern reports a value if it holds at least half of the votes, which happened on \StConsMixedReached\% of the questions in the three-vendor consensus and on \StConsSameReached\% in the Claude consensus. The remaining \StConsMixedNoConsensus{} and \StConsSameNoConsensus{} questions, on which all three members differ, count as wrong. On one question of the three-vendor consensus the reported value is ``none'', because two replies contain no answer; it counts as wrong as well. The six Claude runs are the run of direct calls and the five Claude agents: the three members of the Claude consensus, the Claude member of the three-vendor consensus and the first agent of the Claude review. Table~\ref{tab:groups} compares each group and the persona run with the mean of the runs that none of its members produced. These are five runs for the three-vendor consensus and the Claude review, three for the Claude consensus, and all six for the Kimi review, the review without the reply and the persona run.

\paragraph{Variants of the consensus.} If a question without a consensus received the answer of one of the members instead, the accuracy would be \StConsMixedTieLo\% to \StConsMixedTieHi\% for the three-vendor consensus and \StConsSameTieLo\% to \StConsSameTieHi\% for the Claude consensus, depending on the member. The three variants of the Claude consensus differ from a single Claude call by \StConsSameTieVsSingleOtherA{}, \StConsSameTieVsSingleOtherB{} and \StConsSameTieVsSingle{} points. The interval of the largest difference excludes zero narrowly ([\StConsSameTieVsSingleLo, \StConsSameTieVsSingleHi]; sign-flip permutation test over the questions, $p=\StConsSameTieVsSingleP$), and the other two intervals include zero. Each variant depends on the order of the members, so we do not interpret this difference.

\paragraph{Replay of the three-vendor vote.} The Claude and GPT members of the three-vendor consensus give the same answer on \StConsMixedStrongAgree{} of the \StNQ{} questions. Two equal votes of three reach the threshold of one half, so on these questions the vote of the Kimi member cannot change the decision. If the Kimi member were asked only on the other \StGatedRest{} questions, the mean list cost of the saved calls would be \StGatedCents{} instead of \StGatedFullCents{} cents per question (\StGatedSaving\% lower). This is a replay of saved calls and not a measurement: the order of the members was chosen after the run, and conditional calls would change the scheduling and the state of the agents. The errors of the two stronger members overlap: Claude is wrong on \StWrongClaude{} questions, GPT on \StWrongGpt{} and both on \StWrongBoth{}, where \StWrongExpected{} would be expected if their errors were independent.

\paragraph{Probes of model outputs.} The reasoning probe of Section~\ref{sec:inside} sends the system message of the chain-of-thought call, which asks the model to think step by step about the request and to return a list of steps and a conclusion as JSON. The probe was run with two example inputs of the form that the phase produces (an intent label, a complexity level and a list of entities). An output counts as usable if it passes the test of the reasoning phase: it parses as JSON and contains a list of steps and a conclusion. The perception probe sends the system message of the perception call with each question of the first batch and applies the test of the perception phase in the same way. The Kimi model was called with the temperature that the phase sets, the other models without it. The records of the paid runs contain the number of output tokens of every call but neither its text nor its stop reason, so for these runs the two probes are the evidence of why an output was not used. The strategies that an agent selects without a model were recorded by running the released code on every question.

\paragraph{Further details of the implementation.} The caller profile has 21 preference fields, ten of which are updated by an exponential moving average with rate 0.1; the request pipeline supplies signals for three of them. The profile sets behavior parameters only once a caller has ten interactions. The perception call also returns an urgency level and three style signals, and the configuration provides a model setting for each phase. Embeddings are zero vectors unless a key for an embedding service is configured. Under the ReAct strategy, the ReAct call names an action, which is not executed. The package with the group patterns also contains an agent registry with health checks, which the patterns do not need and our runs do not use. Of the two prototypes, the AP2 handler has no connection to the agent, while the UCP handler calls the agent and discards its result. A cost guardrail with limits per request and per day is consulted before the calls of the reasoning phase only and records their cost under one key for all callers. The A2A handler accepts the methods \texttt{tasks/send}, \texttt{tasks/sendSubscribe}, \texttt{tasks/get} and \texttt{tasks/cancel}, as in version~0.1.0 of the specification. The agent card announces version~0.3.0, which names the first two methods \texttt{message/send} and \texttt{message/stream}~\citep{a2a2025spec}, so a client written to the announced version cannot call the handler. The system's own A2A client can send tasks to the handler, but the handler rejects its \texttt{tasks/get} and \texttt{tasks/cancel} calls, because client and handler name the task identifier differently. New skills are created as progenitors from three similar episodes. Because outcomes are recorded only for skills that were used, a progenitor, which is never used, cannot be promoted. The four memory stores are held in memory by both entry points, this server and a server for the Model Context Protocol (MCP), which connects an agent to tools~\citep{anthropic2024mcp}. Database stores exist in the code but are not instantiated, and the component that caps and consolidates the stores is not connected. The repository's README and guides, by contrast, describe PostgreSQL persistence and skills that mature with use.

\paragraph{Interrupted runs.} During the first starter-skill run with the healthcare persona on the released code, the computer went to sleep, and \StInterruptedLost{} requests that were in flight were lost. We repeated this run in full, and Table~\ref{tab:starter} reports the repetition. The perception probe stopped after \StPerceptionInterruptedAfter{} of its \StPerceptionProbeCalls{} calls for the same reason and was completed afterwards.

\paragraph{A defect that we suspected and did not observe.} The execution phase keeps the text of the current request in a field of an object that all requests share, so concurrent requests might receive each other's replies. In \StRaceN{} requests to an agent on a small model, at up to \StRaceConc{} concurrent requests, each of which asked for a different code word, every reply contained its own code word. We therefore regard it as a hazard that depends on the steps of a plan and do not count it as an observed failure.

\paragraph{Cost.} The runs that this paper reports made about \StCallsTotal{} model calls and cost about \StUsdTotal{} US dollars at list prices. The calls of the run that repeated the interrupted starter-skill run were not logged; these figures use the calls of the interrupted run in their place. Pilots, probes and the interrupted run cost about \StUsdOther{} dollars more. Cache reads, where a model reports them, are priced as input. For \StTinyCalls{} calls of the GPT agent (two answer calls, two perception calls and one reasoning call) and \StTinyDirect{} direct call to the GPT model, the service reported two input tokens, although every prompt is longer. One of the two answer calls and the direct call concern the same question, so the sorted token counts of Section~\ref{sec:inside} differ in one call. The list cost of these calls is understated by less than one cent in total.

\paragraph{Statistics.} All intervals are percentile bootstrap intervals over questions, with 2{,}000 resamples and a fixed seed. For the split task we use 200{,}000 resamples, because on \StSplitN{} questions an interval end moves in steps of one question (\StSplitStep{} points). The questions are the \StNQ{} of the three batches, the \StNQBatch{} of the first batch for the skill runs, the \StNPerDomain{} of a subject area in Table~\ref{tab:domains}, or the \StSplitN{} of the split task. Differences between two configurations are computed per question and resampled jointly; where a configuration is represented by several agents, the value of a question is the share of these agents that answer it correctly. Only questions are resampled, so the intervals do not cover the variation between repeated runs of a group.

\paragraph{Single batches.} Table~\ref{tab:batches} shows how the differences vary between the batches: the Claude review differs from a single Claude call by \StPipeSameBatchA{}, \StPipeSameBatchB{} and \StPipeSameBatchC{} points. Of the \StBatchIntervals{} single-batch intervals in that table, two exclude zero as printed: the one for the Claude consensus in the third batch, and the one for the Claude review in the second batch, whose lower end is at \StPipeSameBatchBLo{} points with our 2{,}000 resamples and at \StPipeSameBatchBLoMany{} points with 200{,}000 resamples. About one of \StBatchIntervals{} such intervals would be expected to exclude zero by chance.

\paragraph{Six runs of one call.} We treat the run of direct calls and the five Claude agents as runs of one call because their answer calls have the same input-token counts (Section~\ref{sec:inside}) and their answers have the same length (\StOutTokDirect{} and \StOutTokAgents{} output tokens on average). The run of direct calls also differs from an agent on \StDirectAgentDiffLo\% to \StDirectAgentDiffHi\% of the questions, about as often as two agents differ from each other (\StRepeatPairLo\% to \StRepeatPairHi\% over the ten pairs). In the first batch the run of direct calls was the highest of the six, and against it alone the intervals of the Claude review and of the persona run excluded zero; over all questions it is the lowest of the six. Against the run of direct calls alone, the four groups and the persona run of Table~\ref{tab:groups} differ by \StConsMixedVsDirect{}, \StConsSameVsDirect{}, \StPipeSameVsDirect{}, \StPipeCrossVsDirect{} and \StPersonaVsDirect{} points over all \StNQ{} questions. Exact sign tests on the questions on which the two differ give $p=\StPipeSameSignP$ for the Claude review (\StPipeSameWinsDirect{} questions against \StPipeSameLossesDirect{}) and $p=\StPersonaSignP$ for the persona run (\StPersonaWinsDirect{} against \StPersonaLossesDirect{}). The Kimi review is right on \StPipeCrossWinsDirect{} questions that the run of direct calls misses and wrong on \StPipeCrossLossesDirect{}. We draw no conclusion from a difference that depends on which run of the same call serves as the baseline.

\paragraph{Rounding and latencies.} Numbers are rounded to the nearest value, halves away from zero, and differences are computed before rounding, so a printed difference can deviate by 0.1 from the difference of two printed percentages. Latencies are measured at the caller. The direct calls and the agents ran with different numbers of parallel requests. The answer call takes \StAnswerLatAgentClaude{}, \StAnswerLatAgentGpt{} and \StAnswerLatAgentKimi{} seconds inside a Claude, GPT and Kimi agent and \StAnswerLatDirectClaude{}, \StAnswerLatDirectGpt{} and \StAnswerLatDirectKimi{} seconds as a direct call, so the difference in load had little effect on the time ratios.

\begin{table}[t]
\centering\small
\setlength{\tabcolsep}{4pt}
\begin{tabular}{@{}lrrrr@{}}
\toprule
 & \multicolumn{2}{c}{1 at a time} & \multicolumn{2}{c}{32 at a time} \\
\cmidrule(lr){2-3}\cmidrule(l){4-5}
Server and protocol & p50 & p95 & p50 & req./s \\
\midrule
Bare application, REST & 0.2 & 0.3 & 3 & 7{,}677 \\
\midrule
Gateway, REST & 3.9 & 6.1 & 86 & 271 \\
Gateway, A2A & 3.9 & 6.1 & 86 & 270 \\
Gateway, AG-UI & 1.6 & 2.3 & 32 & 718 \\
Gateway, A2UI & 1.6 & 2.3 & 31 & 731 \\
\midrule
All controls, REST & 3.9 & 6.2 & 87 & 267 \\
All controls, A2A & 3.9 & 6.2 & 85 & 267 \\
\bottomrule
\end{tabular}
\caption{Latency in milliseconds and throughput of one server process without a model: a bare web application that returns a stored reply, the gateway with the request pipeline behind it, and the gateway with all optional controls switched on. Medians over five runs of 500 requests, each in a fresh process; the runs with 8 requests at a time are not shown.}
\label{tab:overhead}
\end{table}

\paragraph{Load test.} In the gateway, security headers, an audit log and a metrics endpoint are switched on by environment variables, whereas authentication and rate limiting require a configuration object that the default entry point does not pass; the load test switches all five on in its third mode. The test covers three server modes (a bare web application, the gateway, and the gateway with all optional controls), four protocols and three levels of concurrency. For each combination, a fresh server process receives 100 warm-up requests, which are discarded, and then \StOverheadRequests{} measured requests from a closed-loop generator. This is repeated \StOverheadRuns{} times, and Table~\ref{tab:overhead} reports the median over the runs. Each cell thus measures requests 101 to 600 of a fresh agent instance, and the load test covers four of the seven handlers. Called in process, without HTTP, the agent takes \StInProcessReply{} milliseconds on average for the same range of requests on the reply path and \StInProcessStream{} milliseconds on the streaming path (the request texts differ slightly), so most of the time that the gateway adds is spent in the request pipeline. The medians therefore include the growth of the processing time with the requests served. The optional controls change the medians by less than 0.1 milliseconds with one request at a time. At 32 concurrent requests, one process serves \StStemRps{} requests per second over REST, compared with about \StBaseRps{} for the bare application. The growth of the processing time (Figure~\ref{fig:results}c) was measured by calling one agent instance in process: around the \StDriftServed{}th request, a reply takes \StDriftLast{} milliseconds of processing, whereas the first \StDriftWindow{} requests take \StDriftFirst{} on average. The streaming path stores no episode, but like the reply path it stores a procedure after every successful request, and the lookup among these procedures takes \StDriftStreamLookup{} of the \StDriftStreamLast{} milliseconds that a request needs around the \StDriftServed{}th request.

\paragraph{Failure experiment.} The faulty member is a stub that refuses connections, returns an HTTP error, returns an error reply, replies after three seconds, or stays silent for 6 or 40 seconds and then drops the connection; each case was run one to three times. The healthy members run without a model and return identical replies. The A2A client sets no time limit of its own; the runtime's HTTP client abandons an attempt if no response headers arrive within 300 seconds, a case that we did not test. With the timeout repair and its default limit, a silence of 6 seconds still delays the group by \StStallReleased{} seconds, because its four attempts end before the limit. A limit of 2 seconds bounds the delay for a silence of 6 seconds at \StStallShortLimit{} seconds (Table~\ref{tab:faultfull}), but the fastest of the \StAgentRequests{} agent requests in our group and persona runs took \StFastestRequest{} seconds.

\section{Additional Results}\label{app:results}

\begin{table*}[t]
\centering\small
\begin{tabular}{@{}p{0.215\textwidth}p{0.07\textwidth}p{0.665\textwidth}@{}}
\toprule
Expectation & Evidence & Finding \\
\midrule
The gateway adds little to a request. & P & 3.9\,ms at the median over REST and A2A, most of it in the processing behind the gateway; the time outside the model grows by 9.6\,ms with every 1{,}000 requests served (Appendix~\ref{app:results}). \\
A persona specializes the agent. & S, R & The text of a persona is not part of the prompt that produces the reply. An agent with a persona costs 2.2 times as much as the average Claude agent without a detectable gain in accuracy, and 15 of 72 agent instances with a persona answer their first question with a status message. One of five personas does not load (Sections~\ref{sec:system} and~\ref{sec:skills}). \\
Skills shorten later requests. & S, P, R & A skill that matches a request saves 20 to 32\% of its cost when the requests that the time limit cut off are repeated and counted, once we changed the matching to use the text of the request. The skills shipped with a persona are applied, without their tools, to 64 of 240 requests and answer none. Skills that the agent creates itself are never used (Section~\ref{sec:skills}). \\
Delegation routes a task by capability. & S, P & An agent announces its tools as its capabilities. Two default agents announced none, and all three parts of a task went to the first of them (Section~\ref{sec:robust}). \\
The cost guardrail bounds what a caller spends. & S, R & It counts only the calls of the reasoning phase, 16 to 33\% of the cost of a request (Table~\ref{tab:phasecost}), and it keeps one total for all callers (Appendix~\ref{app:details}). \\
The agent implements A2A 0.3.0 and keeps a persistent memory. & S, P & The A2A handler accepts two method names of version 0.1.0 that version 0.3.0 has renamed. Memory is held in the process, nothing limits its growth, and lookups slow down with every request served (Section~\ref{sec:system} and Appendices~\ref{app:details} and~\ref{app:results}). \\
\bottomrule
\end{tabular}
\caption{Further expectations that the architecture and the documentation of the system suggest, with the evidence (S, P, R as in Table~\ref{tab:claims}) and the finding.}
\label{tab:claimsmore}
\end{table*}

Table~\ref{tab:claimsmore} lists the expectations about the gateway, personas, skills, delegation, the cost guardrail and the storage that Table~\ref{tab:claims} leaves out.

\paragraph{Latency of the gateway.} The gateway adds a few milliseconds to a request, most of which are spent in the request pipeline behind it (Table~\ref{tab:overhead} and Appendix~\ref{app:details}). With one request at a time, a bare web application answers in \StBaseP{} milliseconds at the median. The gateway needs \StStemRestP{} milliseconds over REST and A2A, and \StStemSseP{} milliseconds over AG-UI and A2UI, whose handlers use the streaming path. The processing time outside the model is not constant. It grows linearly with the number of requests that an agent instance has served (Figure~\ref{fig:results}c): by \StDriftProcess{} milliseconds per thousand requests on the reply path and by \StDriftStream{} milliseconds on the streaming path. The time is spent in the memory stores, which grow with every request and are searched linearly. A restart resets it but discards what the agent has stored.

\paragraph{Strategies of the agents.} The fallback of the Kimi perception call (Section~\ref{sec:inside}) is visible in the strategies that the Kimi agents select. On \StFallbackKimiA{} and \StFallbackKimiB{} of the \StNQ{} questions, the two Kimi agents selected the strategy that the released code selects for the same question without any model, compared with \StFallbackClaudeLo{} to \StFallbackClaudeHi{} questions for the Claude agents and \StFallbackGpt{} for the GPT agent (Table~\ref{tab:outputs}). The cost of the answer call, which is highest for Claude, also affects the cost ratio of an agent to the direct call.

\paragraph{Review without the reply.} Table~\ref{tab:withheld} divides the questions by the correctness of the first reply. Where the Kimi agent's reply is wrong, the review ends with the same wrong answer on \StPipeCrossEndsWrongShown{} questions and the reviewer without the reply on \StPipeCrossEndsWrongWithheld{}, so the reviewer makes these errors on its own. Without the reply the reviewer costs \StWithheldCents{} cents per question, and with it \StReviewerCentsLo{} to \StReviewerCentsHi{} cents. One reason is that the reviewer selects the debate strategy less often without the reply (\StWithheldDebate{} of \StNQ{} requests).

\paragraph{Split task.} Table~\ref{tab:split-task} gives the three runs of the split task. The second agent adopts the verdict of the first in \StSplitFollows{} of the \StSplitN{} questions. This verdict is wrong on \StSplitVerdictWrong{} questions, and the pair answers \StSplitRightDespite{} of these correctly.

\paragraph{Cost of a review.} The cost of a review depends on the reasoning strategy of the reviewer. The strategy rules select the debate when the perception phase labels a request as an analysis of medium complexity or as a creative request. This happened in \StPipeSameDebate{} of the \StNQ{} requests to the reviewer of the Claude review and in \StPipeCrossDebate{} of those of the Kimi review, but in only \StClaudeDebateOwn{} of the \StClaudeRequestsAll{} requests in which a Claude agent answered a question without a review. In the Claude review, the reviewer costs \StReviewerCentsDebate{} cents per request with the debate, \StReviewerCentsReflexion{} cents with Reflexion and \StReviewerCentsCot{} cents with chain-of-thought, which it selects for \StReviewerCotSame{} requests; the first agent selects chain-of-thought for \StSolverCot{} of its \StNQ{} requests. Over all requests, the reasoning phase of this reviewer costs \StReviewReasonCents{} cents, compared with \StSolverReasonCents{} cents for the first agent.

\paragraph{The skill path.} We used the matching change (Section~\ref{sec:system}) to measure what the skill path saves when a skill matches. Our prompt contains the trigger of one committed skill without tools, so every request takes the skill path, which makes two model calls, perception and answer. The 30-second default limit of the timeout repair cut off \StShortcutCut{} of these requests (\StSkillRepeatedGpt{} with GPT, \StSkillRepeatedKimi{} with Kimi), which we repeated with a limit of ten minutes. With the cost and the time of both attempts counted, the skill path costs \StSkillRepSaveLo{} to \StSkillRepSaveHi\% less than the full request pipeline and takes \StSkillRepTimeLo{} to \StSkillRepTimeHi\% less time. For this policy, the intervals of the differences in accuracy include zero (Table~\ref{tab:shortcut}, which also gives the first pass alone). The skill path omits the reasoning and planning calls, which pass no text to the answer prompt (Section~\ref{sec:system}). The two runs also differ in concurrency and in the time limit, so the time saved is not due to the omitted calls alone.

\paragraph{Requests given to starter skills.} The matching score adds three points if a trigger pattern occurs in the intent label, two for a domain match, one for each extracted entity whose type the skill lists, and one or two for the maturity level. One starter skill of the finance persona lists numbers as an entity type. The trigger patterns of the starter skills are keywords such as ``market'' or ``patient'', none of which occurs in any of the eight intent labels with which they are compared. A request that was given to a starter skill received either the name of the activated skill with the status ``failed'' or the text of a skipped step with the status ``completed''. The score explains which requests a starter skill received in the released code. With the finance persona, all \StStarterFinanceNumber{} requests that contain a number went to the skill for market analysis, which lists numbers as an entity type and scores a point for each. The other \StStarterEarly{} requests are among the first \StStarterEarlyLast{} of a run, when the maturity points alone decide. After three similar requests that complete, the agent creates a skill of its own, which scores higher than the maturity points for later requests with the same intent label and, as a progenitor, is not applied itself. In a probe without a model, the agent neither used nor promoted a skill of its own in the \StLifecycleAfter{} requests that followed its creation. With the matching change, starter skills are still applied without their tools. Our rule finds their trigger patterns anywhere in a request, including the answer options, and starter skills were then applied to \StStarterRepCaptured{} requests instead of \StStarterCaptured{} (Table~\ref{tab:starter}). They were applied to every request that contains one of their trigger patterns (\StStarterRepFinanceKeyword{} of \StNPerDomainBatch{} with the finance persona, \StStarterRepHealth{} with the healthcare persona and \StStarterRepSre{} with the SRE persona). With the finance persona, the \StStarterRepFinanceNumber{} other requests that contain a number again went to the skill that lists numbers; no other request was given to a starter skill. A skill should also be eligible only if its tools are available, a check that the code lacks and that we did not add.

\paragraph{Test suite.} The repository's test suite collects \StTestsCollected{} tests, of which \StTestsPassed{} pass. The remaining \StTestsFailed{} fail, and one further test file does not load, because two configuration artifacts are missing from the repository; with these artifacts restored, all \StTestsWithArtifacts{} tests pass. The added client and the two changes leave the test results unchanged: the suite passes \StTestsPatchedPassed{} of \StTestsPatchedCollected{} tests, \StTestsNew{} of which belong to the new client, and the failing tests are the same \StTestsFailed{}.

\begin{table}[t]
\centering\small
\setlength{\tabcolsep}{4pt}
\begin{tabular}{@{}llrrrr@{}}
\toprule
Config. & Phase & Calls & Cost & Time & Tokens \\
\midrule
Claude & perception & 1.00 & 4 & 31 & 331 \\
 & reasoning & 1.15 & 16 & 25 & 61 \\
 & planning & 0.02 & 3 & 1 & 1016 \\
 & answer & 1.00 & 77 & 43 & 403 \\
\midrule
GPT & perception & 1.00 & 18 & 16 & 94 \\
 & reasoning & 1.05 & 33 & 35 & 124 \\
 & planning & 0.02 & 1 & 1 & 205 \\
 & answer & 1.00 & 47 & 48 & 162 \\
\midrule
Kimi & perception & 1.00 & 34 & 32 & 591 \\
 & reasoning & 1.54 & 32 & 35 & 389 \\
 & planning & 0.02 & 0 & 1 & 367 \\
 & answer & 1.00 & 33 & 32 & 602 \\
\bottomrule
\end{tabular}
\caption{Model calls of one request by phase of the request pipeline, for agents without a persona that answer a question: calls per request, share of the list cost and of the model time in percent, and output tokens per call. An agent instance plans its first request with a model call and reuses the plan afterwards.}
\label{tab:phasecost}
\end{table}

\begin{table}[t]
\centering\small
\setlength{\tabcolsep}{4pt}
\begin{tabular}{@{}lccc@{}}
\toprule
 & \multicolumn{2}{c}{Outputs that parse} & Strategy as \\
\cmidrule(lr){2-3}
Config. & perception & reasoning & without a model \\
\midrule
Claude & 320 of 320 & 0 of 20 & 559 to 572 \\
GPT & 320 of 320 & 20 of 20 & 480 \\
Kimi & 1 of 320 & 0 of 20 & 955 to 958 \\
\bottomrule
\end{tabular}
\caption{Outputs of the perception model (one call per question of the first batch) and of the main model (chain-of-thought prompt) that pass the parser of the phase, and the number of the 960 questions for which an agent of the paid runs selected the strategy that the agent selects without a model.}
\label{tab:outputs}
\end{table}

\begin{table*}[t]
\centering\small
\begin{tabular}{@{}lccccl@{}}
\toprule
 & \multicolumn{3}{c}{Agent without persona} & \multicolumn{2}{c}{Claude agent with the persona of the area} \\
\cmidrule(lr){2-4}\cmidrule(l){5-6}
Subject area & Claude & GPT & Kimi & Accuracy & Difference from the average Claude agent \\
\midrule
Law & 82.8 & 80.4 & 65.0 & 82.5 & $-0.3$ [$-2.9$, $+2.1$] \\
Health & 84.3 & 86.3 & 80.0 & 82.9 & $-1.3$ [$-4.5$, $+1.8$] \\
Business, economics & 88.8 & 87.9 & 85.6 & 87.5 & $-1.3$ [$-3.1$, $+0.4$] \\
Computer science & 93.1 & 90.8 & 87.5 & 92.1 & $-1.0$ [$-2.7$, $+0.4$] \\
\bottomrule
\end{tabular}
\caption{Accuracy in percent by subject area (240 questions each), and the paired difference between the Claude agent with a persona and the average Claude agent, in points with its 95\% interval over the questions of the area.}
\label{tab:domains}
\end{table*}

\begin{table*}[t]
\centering\small
\setlength{\tabcolsep}{4.5pt}
\begin{tabular}{@{}lllll@{}}
\toprule
Run & First batch & Second batch & Third batch & All questions \\
\midrule
The six Claude runs (\%) & 86.3 to 88.1 & 85.3 to 87.5 & 85.6 to 88.4 & 86.7 to 87.7 \\
\midrule
Consensus, three vendors & $-0.3$ [$-2.9$, $+2.3$] & $-0.5$ [$-2.9$, $+1.7$] & $-2.1$ [$-4.4$, $+0.3$] & $-0.9$ [$-2.4$, $+0.5$] \\
Consensus, three Claude agents & $+0.4$ [$-0.9$, $+1.8$] & $-0.1$ [$-1.6$, $+1.4$] & $+1.6$ [$+0.5$, $+2.8$] & $+0.6$ [$-0.2$, $+1.4$] \\
Review, Claude by Claude & $-1.8$ [$-3.8$, $+0.1$] & $+2.1$ [$+0.1$, $+4.3$] & $+0.3$ [$-1.6$, $+2.4$] & $+0.2$ [$-1.0$, $+1.5$] \\
Review, Kimi by Claude & $-1.3$ [$-3.6$, $+0.8$] & $+2.2$ [$-0.1$, $+4.6$] & $+0.8$ [$-1.1$, $+2.7$] & $+0.6$ [$-0.7$, $+1.9$] \\
Review without the reply & $+0.3$ [$-1.6$, $+2.1$] & $+1.0$ [$-0.6$, $+2.4$] & $-0.8$ [$-2.6$, $+0.9$] & $+0.2$ [$-0.8$, $+1.1$] \\
Claude with persona & $-1.0$ [$-2.9$, $+0.8$] & $-1.5$ [$-3.9$, $+0.7$] & $-0.2$ [$-2.1$, $+1.6$] & $-0.9$ [$-2.0$, $+0.2$] \\
\bottomrule
\end{tabular}
\caption{The runs of Table~\ref{tab:groups} by batch of 320 questions; every batch was run with new agent instances. First row: the lowest and the highest accuracy among the six Claude runs. Other rows: paired difference from a single Claude call in points, with its 95\% interval over the questions.}
\label{tab:batches}
\end{table*}

\begin{table*}[t]
\centering\small
\begin{tabular}{@{}llcccl@{}}
\toprule
First & Its & & \multicolumn{2}{c}{Final answer right (\%)} & Difference, \\
\cmidrule(lr){4-5}
agent & reply & Questions & review & reviewer without the reply & reply shown minus withheld \\
\midrule
Claude & right & 839 & 821 (97.9) & 822 (98.0) & $-0.1$ [$-1.3$, $+1.2$] \\
 & wrong & 121 & 17 (14.0) & 16 (13.2) & $+0.8$ [$-5.8$, $+7.4$] \\
\midrule
Kimi & right & 768 & 740 (96.4) & 738 (96.1) & $+0.3$ [$-0.8$, $+1.4$] \\
 & wrong & 192 & 102 (53.1) & 100 (52.1) & $+1.0$ [$-3.1$, $+5.2$] \\
\bottomrule
\end{tabular}
\caption{The two reviews and the review without the reply, by whether the reply of the first agent is right. The reviewer is a Claude agent in every case; without the reply it receives the instruction and the question of the review only. Differences are paired, in points, with 95\% intervals over the questions of the row.}
\label{tab:withheld}
\end{table*}

\begin{table*}[t]
\centering\small
\begin{tabular}{@{}lccccccc@{}}
\toprule
 & Accuracy & 95\% & \multicolumn{2}{c}{Statement judged correctly (\%)} & Cost & Cost & Time \\
\cmidrule(lr){4-5}
Run & (\%) & interval & first & second & (cents) & (ratio) & (s) \\
\midrule
Direct call, complete question & 93.7 & [88.4, 97.9] & 95.8 & 95.8 & 0.29 & 1.0 & 2.5 \\
Claude agent, complete question & 93.7 & [88.4, 97.9] & 95.8 & 95.8 & 0.37 & 1.3 & 7.4 \\
Pipeline pattern, one statement each & 92.6 & [87.4, 97.9] & 95.8 & 94.7 & 1.64 & 5.7 & 22.3 \\
\bottomrule
\end{tabular}
\caption{The split task on the 95 two-statement questions (52 from mathematics and 43 from computer science). In the pipeline pattern, the first agent receives the first statement, and the second agent receives the second statement, the options and the first agent's reply. A statement counts as judged correctly if the chosen option gives it its true value. Costs are list prices, with their ratio to the direct call.}
\label{tab:split-task}
\end{table*}

\begin{table*}[t]
\centering\small
\begin{tabular}{@{}llcccccc@{}}
\toprule
 & & Skills & \multicolumn{2}{c}{Given to a skill} & \multicolumn{2}{c}{All 80 requests} & Status \\
\cmidrule(lr){4-5}\cmidrule(lr){6-7}
Persona & Code & (usable) & requests & answered & answered & correct & ``failed'' \\
\midrule
Finance & released & 3 (3) & 46 & 0 & 34 & 27 & 11 \\
 & matching change & 3 (3) & 68 & 1 & 13 & 8 & 14 \\
\midrule
Healthcare & released & 3 (1) & 6 & 0 & 74 & 63 & 3 \\
 & matching change & 3 (1) & 24 & 0 & 53 & 43 & 6 \\
\midrule
SRE & released & 3 (3) & 12 & 0 & 68 & 66 & 9 \\
 & matching change & 3 (3) & 9 & 0 & 70 & 69 & 7 \\
\midrule
Legal & released & 3 (0) & 0 & 0 & 79 & 62 & 0 \\
 & matching change & 3 (0) & 0 & 0 & 79 & 62 & 0 \\
\midrule
Research & released & 0 (0) & 0 & 0 & 80 & 78 & 0 \\
 & matching change & 0 (0) & 0 & 0 & 79 & 76 & 0 \\
\bottomrule
\end{tabular}
\caption{Claude agents with a persona and its starter skills, without a tool server, on the 80 questions of the first batch in its subject area (the SRE persona receives the computer-science questions). \emph{Skills}: starter skills that the server registers and, in parentheses, those that are committed or mature and can therefore be applied. No skill is registered for the research persona, whose tags do not match the name of its skill module, and the skills of the legal persona are progenitors.}
\label{tab:starter}
\end{table*}

\begin{table*}[t]
\centering\small
\begin{tabular}{@{}lclcccc@{}}
\toprule
 & Acc. & Difference from & \multicolumn{2}{c}{Cost} & \multicolumn{2}{c}{Time} \\
\cmidrule(lr){4-5}\cmidrule(l){6-7}
Policy & (\%) & the full request pipeline & cents & saved & s & saved \\
\midrule
Claude, no request cut off & 87.5 & $+0.4$ [$-1.4$, $+2.1$] & 0.52 & 20 & 6.5 & 36 \\
\midrule
GPT, first pass & 84.7 & $-2.5$ [$-5.3$, $0.0$] & 0.31 & 34 & 5.8 & 34 \\
GPT, with 2 repeats & 85.3 & $-1.9$ [$-4.4$, $+0.6$] & 0.32 & 32 & 6.0 & 32 \\
\midrule
Kimi, first pass & 74.7 & $-2.2$ [$-5.6$, $+1.4$] & 0.40 & 32 & 13.9 & 42 \\
Kimi, with 26 repeats & 79.4 & $+2.5$ [$-0.2$, $+5.5$] & 0.47 & 20 & 16.6 & 31 \\
\bottomrule
\end{tabular}
\caption{The skill path (perception and answer call) with one matching skill without tools on the 320 questions of the first batch, against the full request pipeline of the same configuration on these questions (accuracy 87.1, 87.2 and 76.9\%; 0.65, 0.47 and 0.59 cents and 10.2, 8.8 and 24.2 seconds per question). \emph{First pass}: every question once, with the default limit of 30 seconds; a request that the limit cuts off has no answer. \emph{With repeats}: the cut-off requests repeated with a limit of ten minutes, cost and time summed over the attempts; the time between the passes is not included. The full request pipeline ran without a time limit, and 19\% of its Kimi requests took longer than 30 seconds, so the rows of the first pass apply the limit to the skill path only. Differences are paired, in points, with 95\% intervals; savings are in percent.}
\label{tab:shortcut}
\end{table*}

\begin{table*}[t]
\centering\small
\begin{tabular}{@{}llcccccc@{}}
\toprule
 & & Requests to the & Delay & Consensus & \multicolumn{2}{c}{Pipeline, faulty member} & Delegation \\
\cmidrule(lr){6-7}
Code & Faulty member & faulty member & (s) & (replies) & last (stages) & first (stages) & (parts) \\
\midrule
Released & None & 1 & 0.0 & yes (3) & yes (2) & yes (2) & yes (3) \\
 & Refuses connections & 0 & 3.5 & yes (2) & no (1) & no (0) & no (2) \\
 & Returns HTTP 500 & 4 & 3.5 & yes (2) & no (1) & no (0) & no (2) \\
 & Returns an error reply & 4 & 3.5 & yes (2) & no (1) & no (0) & no (2) \\
 & Replies after 3\,s & 1 & 3.0 & yes (3) & yes (2) & yes (2) & yes (3) \\
 & Silent for 6\,s & 4 & 27.5 & yes (2) & no (1) & no (0) & no (2) \\
 & Silent for 40\,s & 4 & 163.6 & yes (2) & no (1) & no (0) & no (2) \\
\midrule
Repair, 30\,s & None & 1 & 0.0 & yes (3) & yes (2) & yes (2) & yes (3) \\
 & Refuses connections & 0 & 3.5 & yes (2) & no (1) & no (0) & no (2) \\
 & Returns HTTP 500 & 4 & 3.5 & yes (2) & no (1) & no (0) & no (2) \\
 & Returns an error reply & 1 & 0.0 & yes (2) & no (1) & no (0) & no (2) \\
 & Replies after 3\,s & 1 & 3.0 & yes (3) & yes (2) & yes (2) & yes (3) \\
 & Silent for 6\,s & 4 & 27.5 & yes (2) & no (1) & no (0) & no (2) \\
 & Silent for 40\,s & 1 & 30.0 & yes (2) & no (1) & no (0) & no (2) \\
\midrule
Repair, 2\,s & None & 1 & 0.0 & yes (3) & yes (2) & yes (2) & yes (3) \\
 & Refuses connections & 0 & 3.5 & yes (2) & no (1) & no (0) & no (2) \\
 & Returns HTTP 500 & 3 & 3.5 & yes (2) & no (1) & no (0) & no (2) \\
 & Returns an error reply & 1 & 0.0 & yes (2) & no (1) & no (0) & no (2) \\
 & Replies after 3\,s & 1 & 2.0 & yes (2) & no (1) & no (0) & no (2) \\
 & Silent for 6\,s & 1 & 2.0 & yes (2) & no (1) & no (0) & no (2) \\
\bottomrule
\end{tabular}
\caption{Complete results of the failure experiment with a consensus of three members, a pipeline pattern of two stages and a delegation of three parts, for the released code and for the timeout repair with limits of 30 and 2 seconds. ``yes'' and ``no'' state whether the pattern reports success; the number in parentheses gives the replies that the consensus counted, the stages that the pipeline pattern completed, and the parts that the delegation completed. The limit of 2 seconds also cuts off the member that replies after three seconds.}
\label{tab:faultfull}
\end{table*}

\begin{table}[t]
\centering\small
\setlength{\tabcolsep}{5pt}
\begin{tabular}{@{}lccc@{}}
\toprule
Answers of the members & Replies & Success & Value \\
\midrule
A, A, A & 3 & yes & A \\
A, A, B & 3 & yes & A \\
A, B, C & 3 & no & none \\
A, B, down & 2 & yes & A \\
B, A, down & 2 & yes & B \\
A, down, down & 1 & yes & A \\
A, B & 2 & yes & A \\
down, down, down & 0 & no & none \\
\bottomrule
\end{tabular}
\caption{What the consensus pattern of the released code reports, with its default threshold of one half, for members that return a fixed answer or are down.}
\label{tab:split}
\end{table}

\begin{table}[t]
\centering\small
\setlength{\tabcolsep}{4pt}
\begin{tabular}{@{}lrrrr@{}}
\toprule
Copy of the code & Tests & Pass & Fail & Files \\
\midrule
Repository at the studied revision & 535 & 526 & 9 & 1 \\
The same, two artifacts restored & 575 & 575 & 0 & 0 \\
With the added model client & 541 & 532 & 9 & 1 \\
With the client and both changes & 541 & 532 & 9 & 1 \\
\bottomrule
\end{tabular}
\caption{Test suite of the copies of the code, run without credentials. \emph{Files}: test files that do not load.}
\label{tab:tests}
\end{table}

\end{document}